\documentclass[journal,letterpaper]{IEEEtran}

\usepackage{amsmath,amssymb,mathtools}
\usepackage{graphicx}
\usepackage[caption=false,font=footnotesize]{subfig}
\usepackage{booktabs}
\usepackage{algorithm,algorithmic}
\usepackage{cite}
\usepackage[hidelinks]{hyperref}

\newtheorem{theorem}{Theorem}
\newtheorem{remark}{Remark}
\newtheorem{corollary}{Corollary}
\DeclareMathOperator*{\argmin}{arg\,min}
\newcommand{\R}{\mathbb R}
\newcommand{\F}{\mathcal F}
\newcommand{\A}{\mathcal A}

\begin{document}
\flushbottom
\bstctlcite{IEEE:BSTcontrol}

\title{Worst-Case Performance Guarantees for Channel Gain Map Reconstruction: A Minimax Approach}
\author{Xinwei~Zhao, Xiao~Ma, \emph{Senior Member, IEEE}, and Rui~Zhang, \emph{Fellow, IEEE}
\thanks{Xinwei Zhao and Xiao Ma are with the School of Computer Science and Engineering,
Sun Yat-sen University, Guangzhou 510006, China. Xiao Ma is also with the
Guangdong Key Laboratory of Information Security Technology,
Sun Yat-sen University, Guangzhou 510006, China
(e-mail: zhaoxw9@mail2.sysu.edu.cn, maxiao@mail.sysu.edu.cn).}
\thanks{Rui Zhang is with the Department of Electrical and Computer Engineering,
National University of Singapore, Singapore 117583, Singapore
(e-mail: elezhang@nus.edu.sg).~(\emph{Corresponding author:} Rui Zhang)}
}

\maketitle

\begin{abstract}
This paper establishes worst-case reconstruction-error bounds for channel gain maps (CGMs) under incomplete prior knowledge and limited measurements. When prior knowledge does not uniquely determine the CGM, multiple admissible maps may agree with the observed measurements while differing at unmeasured locations. In this case, accurate reconstruction of one map does not necessarily ensure comparable accuracy for other admissible maps. This motivates seeking an error bound that holds for every admissible CGM, regardless of which one is the ground truth. However, deriving such a bound directly is challenging due to the complexity of the admissible CGM class. To address this challenge, we develop a tractable mini-minimax framework using a graph-based outer relaxation that characterizes uncertainty in spatial channel variation. We derive the exact minimax risk of the relaxed class and construct a reconstruction rule that attains it, yielding an achievable error guarantee for every admissible CGM whenever the prior constraints are valid. The resulting bound can be computed before data acquisition and used to guide measurement-location selection and measurement-budget determination under prescribed error tolerances. Ray-tracing simulations in an urban environment demonstrate how this bound can guide uncertainty-aware measurement placement and characterize the tradeoff between measurement budget and guaranteed reconstruction accuracy.
\end{abstract}


\section{Introduction}\label{sec:introduction}
A channel knowledge map (CKM) provides site-specific wireless channel information associated with transmitter and/or receiver locations, reflecting the local propagation environment~\cite{zeng2021toward,zeng2024tutorial,ren2026construction}. By exploiting such location-dependent channel knowledge, CKMs facilitate channel inference and environment-aware communication design while reducing the overhead of real-time channel state information (CSI) acquisition. Among the various types of CKMs, the channel gain map (CGM) characterizes the spatial distribution of channel power gains over a region of interest~\cite{romero2022radiomap,sun2025scatterer,sun2026virtualscatterer}. However, obtaining a detailed CGM over a large region can require extensive channel measurements, resulting in substantial measurement overhead.

To reduce this overhead, CGMs can be reconstructed from a limited number of channel measurements by exploiting spatial relationships and prior knowledge of the propagation environment~\cite{Zhang2021Radio,Ma2026X2X}. Such prior knowledge may include transmitter locations, building geometry, and propagation characteristics. Nevertheless, this information may be insufficient to uniquely determine the ground-truth CGM. For example, even when the geometry is known, uncertainties in building materials and other propagation parameters can lead to different spatial distributions of channel gains. Multiple CGMs may be consistent with the same prior knowledge and measured channel gains while differing at unmeasured locations.

This ambiguity raises a fundamental question about the reliability of CGM reconstruction. A reconstruction rule may achieve a small error for one CGM but incur a substantially larger error for another CGM consistent with the same available information. Therefore, it is desirable to establish, for any given set of measurement locations, a worst-case reconstruction-error bound that holds uniformly over all CGMs consistent with the available prior knowledge. Such a bound would allow reconstruction reliability to be assessed across different measurement-location choices. Moreover, if the bound can be evaluated before measurements are acquired, it can be used to guide measurement-location selection and determine sufficient measurement budgets under prescribed error tolerances.

\subsection{Main Contributions}

Establishing such guarantees is challenging since incomplete knowledge of the propagation environment makes it difficult to characterize all possible CGMs. To address this challenge, we develop a tractable approach that uses physical prior knowledge to bound spatial channel-gain variation. The main contributions are summarized as follows.

\begin{itemize}
    \item We establish worst-case reconstruction-error bounds for any given set of measurement locations. By considering a broader class of CGMs, we derive its exact minimax reconstruction risk and construct a reconstruction rule that attains it. When the prior constraints are valid, the resulting bound provides an achievable reconstruction-error guarantee for every physically admissible CGM.

    \item We further tighten this bound using prior knowledge of spatial channel-gain variation. The resulting bound depends only on prior information and measurement locations, allowing it to be evaluated before data acquisition. We then develop a practical algorithm to select measurement locations with the aim of minimizing this bound under a prescribed measurement budget.

    \item We analyze how inaccuracies in prior knowledge of local channel-gain variation affect the computed error bounds and measurement-selection performance. We further establish conditions for ensuring valid reconstruction-error guarantees and develop a correction method when estimation-error margins are available.

    \item We evaluate the proposed framework through ray-tracing simulations in an urban environment. The results illustrate how the proposed bounds can quantify worst-case reconstruction uncertainty, guide measurement-location selection, and determine sufficient measurement budgets under prescribed error tolerances.
\end{itemize}

\subsection{Related Work}

CGM reconstruction has been widely studied using spatial interpolation and statistical models. Kriging~\cite{Cressie1990Kriging} provides a classical framework for spatial prediction and has been applied to distributed CGM tracking~\cite{dallanese2011kriging}. Gaussian process regression has also been used for urban radio map reconstruction~\cite{zhang2022knngpr}. Beyond reconstruction methods, the selection and density of measurement locations have also attracted attention. Measurement-location selection under a random-field model has been investigated using average mean-squared reconstruction error as the design criterion~\cite{song2026measurements}, while the effects of sampling density and the number of observations on average channel prediction error have been studied in~\cite{xu2024data}. These studies provide valuable guidance for CGM reconstruction and measurement design, primarily through prediction accuracy and average-error criteria. An important complementary question is what reconstruction accuracy can be guaranteed uniformly over all CGMs consistent with incomplete physical prior knowledge.

Such worst-case guarantees have received comparatively limited attention in the CKM literature. Under a free-space propagation model, reconstruction-error bounds have been derived for conventional interpolation methods~\cite{romero2024theoretical}. These results establish useful connections between spatial sampling and reconstruction accuracy. In more general propagation environments, however, uncertainties in physical parameters may give rise to multiple CGMs consistent with the same prior knowledge. Establishing computable and achievable worst-case reconstruction-error bounds for arbitrary measurement-location choices under such uncertainty remains challenging.

A useful theoretical perspective is to view CGM reconstruction as a function approximation problem, where an unknown spatial function is reconstructed from observations at a limited number of locations. In worst-case function approximation, prior constraints such as Lipschitz continuity restrict how much a function can vary across space, allowing reconstruction-error bounds to be established at unobserved locations~\cite{regier2015miniminimax}. In practical CGM reconstruction, the spatial region is often discretized into cells, each associated with a representative channel gain~\cite{sun2025scatterer,sun2026virtualscatterer}. Such a representation also allows CGMs to be viewed as signals on spatial graphs, connecting the reconstruction problem to graph signal processing~\cite{shuman2013emerging,ortega2018graph}. Graph signal processing methods have been applied to radio map interpolation~\cite{redondi2018interpolation}, while graph neural networks have been used to reconstruct CGMs from sparse observations~\cite{chen2023graph}. From a theoretical perspective, optimal recovery of graph signals investigates the reconstruction accuracy achievable from partial observations under constraints on the unknown signal~\cite{foucart2023optimal}. These connections suggest that quantitative constraints on spatial channel-gain variation can provide a foundation for worst-case reconstruction analysis, as pursued in this paper.


\subsection{Paper Organization}

The remainder of this paper is organized as follows. Sec.~\ref{sec:formulation} formulates the worst-case CGM reconstruction problem and discusses the challenges of solving it. Sec.~\ref{sec:prior-model} develops a graph-based outer relaxation of the admissible CGM class using local spatial-variation bounds. Sec.~\ref{sec:guarantees} derives the exact minimax risk of the relaxed class, constructs a reconstruction rule that attains this risk, and further tightens the resulting error bound. Sec.~\ref{sec:selection} presents a measurement-location selection algorithm based on the derived bound. Sec.~\ref{sec:weight-estimation} analyzes the effects of errors in estimated spatial-variation bounds and establishes conditions for valid reconstruction-error guarantees. Sec.~\ref{sec:numerical} presents numerical results based on ray-tracing simulations. Finally, Sec.~\ref{sec:conclusion} concludes the paper.

\section{Problem Formulation}\label{sec:formulation}


We consider CGM reconstruction over a bounded region on a horizontal receiver plane. The transmitter locations are assumed known and fixed throughout this paper. The receiver region is partitioned into $K$ nonoverlapping cells indexed by the set $\mathcal K=\{1,\ldots,K\}$. For each $k\in\mathcal K$, let $\boldsymbol c_k\in\R^2$ denote the center of the $k$th cell, which serves as its representative spatial location. A representative channel power gain is then assigned to each cell, for example, using the gain at the cell center or a suitable local average within the cell. Let $\boldsymbol h^*=(h^*_1,\ldots,h^*_K)^{\mathsf T}\in\R^K$ denote the ground-truth CGM, where $h^*_k$ is the representative channel power gain in dB associated with the $k$th cell. For a measurement set $\mathcal S\subseteq\mathcal K$ with $|\mathcal S|=m<K$, the reconstructed CGM is given by
\begin{equation*}
\widehat{\boldsymbol h}
=\A_{\mathcal S}\left(M_{\mathcal S}\boldsymbol h^*\right),
\end{equation*}
where $M_{\mathcal S}\in\{0,1\}^{m\times K}$ is the row-selection matrix associated with $\mathcal S$, so that $M_{\mathcal S}\boldsymbol h^*$ contains the measured entries of $\boldsymbol h^*$, and $\A_{\mathcal S}:\R^m\to\R^K$ is a reconstruction rule that estimates the complete CGM from these observations. The same formulation extends naturally to a three-dimensional~(3D) receiver region by replacing the planar cells with volumetric cells.

Let $\mathcal U=\mathcal K\setminus\mathcal S$ denote the set of unmeasured cells. For a deterministic reconstruction rule $\A_{\mathcal S}$ and $1\leq p\leq\infty$, we define the reconstruction error over $\mathcal U$ as
\begin{equation}
 E_p(\A_{\mathcal S},\boldsymbol h^*;\mathcal S)
 =
 \begin{cases}
 \displaystyle
 \left(
 \frac{1}{|\mathcal U|}
 \sum_{k\in\mathcal U}
 |\widehat h_k-h^*_k|^p
 \right)^{\frac{1}{p}},
 & 1\leq p<\infty,\\[2ex]
 \displaystyle
 \max_{k\in\mathcal U}|\widehat h_k-h^*_k|,
 & p=\infty.
 \end{cases}
 \label{eq:map-error}
\end{equation}
This metric measures the normalized $\ell_p$ reconstruction error over the unmeasured cells. In particular, $p=1$, $p=2$, and $p=\infty$ yield the mean absolute error (MAE), root mean square error (RMSE), and maximum absolute error, respectively.

\subsection{Objective}\label{sec:problem-formulation}

Let $\mathcal I$ denote the deterministic prior knowledge available before the measurements are collected. Such knowledge may include, for example, the transmitter location and building geometry. Based on $\mathcal I$, we define the admissible CGM class as
\begin{equation*}
 \mathcal H(\mathcal I)
 =
 \left\{
 \boldsymbol h\in\R^K:
 \boldsymbol h \text{ is consistent with } \mathcal I
 \right\}.
\end{equation*}
Here, $\mathcal H(\mathcal I)$ is assumed to be nonempty and to contain the ground-truth CGM $\boldsymbol h^*$. More informative prior knowledge generally leads to a smaller admissible class. In the limiting case where $\mathcal I$ uniquely specifies $\boldsymbol h^*$, we have $\mathcal H(\mathcal I)=\{\boldsymbol h^*\}$.

\textbf{Example:} Consider an ideal point-source propagation model with a known source or transmitter location and inverse-square distance power decay. Let $d_k>0$ denote the known distance from the source to the center of the $k$th cell and let $d_0>0$ be a fixed reference distance. For an unknown reference gain parameter $\beta>0$, the channel gain in dB is
$h_k(\beta)=10\log_{10}\beta-20\log_{10}(d_k/d_0).$
The corresponding prior knowledge induces the admissible CGM class
\begin{equation*}
\mathcal H(\mathcal I)
 =
 \left\{
 \boldsymbol h(\beta)
 =
 \bigl(h_1(\beta),\ldots,h_K(\beta)\bigr)^{\mathsf T}
 : \beta>0
 \right\}.
\end{equation*}
All admissible CGMs have the same known spatial decay pattern and differ only by the common additive offset $10\log_{10}\beta$.

When $\mathcal H(\mathcal I)\neq\{\boldsymbol h^*\}$, the available prior knowledge alone is insufficient to uniquely determine $\boldsymbol h^*$. Measurements collected at selected or random locations, together with an appropriate reconstruction rule, are therefore needed to reduce the remaining uncertainty. Since the ground-truth CGM $\boldsymbol h^*$ is unknown prior to measurement, the performance of a reconstruction rule should be evaluated uniformly over all maps consistent with the prior knowledge $\mathcal I$. For a fixed measurement set $\mathcal S$, we define the \emph{worst-case $\ell_p$ risk} of $\A_{\mathcal S}$ over $\mathcal H(\mathcal I)$ as
\begin{equation}
 \mathfrak R_p(\A_{\mathcal S};\mathcal H(\mathcal I),\mathcal S)
 =
 \sup_{\boldsymbol h\in\mathcal H(\mathcal I)}
 E_p(\A_{\mathcal S},\boldsymbol h;\mathcal S).
 \label{eq:risk}
\end{equation}
For each candidate $\boldsymbol h\in\mathcal H(\mathcal I)$, the error $E_p(\A_{\mathcal S},\boldsymbol h;\mathcal S)$ is evaluated by treating $\boldsymbol h$ as the ground-truth CGM and forming the corresponding reconstruction
$\widehat{\boldsymbol h}=\A_{\mathcal S}(M_{\mathcal S}\boldsymbol h)$. The supremum in \eqref{eq:risk} accounts for the uncertainty about the true CGM within the admissible class.

Given $\mathcal S$, we then seek a reconstruction rule that minimizes this worst-case risk. The resulting \emph{minimax risk} is defined as
\begin{equation}
 \mathfrak R_p^\star(\mathcal H(\mathcal I),\mathcal S)
 =
 \inf_{\A_{\mathcal S}}
 \mathfrak R_p(\A_{\mathcal S};\mathcal H(\mathcal I),\mathcal S).
 \label{eq:minimax-risk}
\end{equation}
If the infimum is attained, any attaining reconstruction rule is minimax optimal for the measurement set $\mathcal S$. Even after optimizing the reconstruction rule, however, the minimax risk still depends on the choice of measurement locations. Thus, under a measurement budget $1\leq m<K$, the measurement set should itself be selected to minimize the corresponding minimax risk:
\begin{equation}
 \begin{aligned}
 \min_{\substack{\mathcal S\subseteq\mathcal K\\|\mathcal S|=m}}
 \mathfrak R_p^\star(\mathcal H(\mathcal I),\mathcal S)
 =
 \min_{\substack{\mathcal S\subseteq\mathcal K\\|\mathcal S|=m}}
 \inf_{\A_{\mathcal S}}
 \sup_{\boldsymbol h\in\mathcal H(\mathcal I)}
 E_p(\A_{\mathcal S},\boldsymbol h;\mathcal S).
 \end{aligned}
 \label{eq:mini-minimax}
\end{equation}
We refer to this outer optimization over the measurement set as the \emph{mini-minimax} problem. Both the measurement set and its associated reconstruction rule are designed based solely on the prior knowledge $\mathcal I$ before the actual measurement values are observed.

Our objective is to jointly design the measurement set $\mathcal S$ and the reconstruction rule $\A_{\mathcal S}$ under a prescribed measurement budget $m$ so as to minimize the worst-case reconstruction error. Since the minimax risk $\mathfrak R_p^\star(\mathcal H(\mathcal I),\mathcal S)$ already incorporates the optimization over reconstruction rules, an optimal measurement set satisfies
\begin{equation*}
 \mathcal S_{m,p}^\star\in
 \argmin_{\substack{\mathcal S\subseteq\mathcal K\\|\mathcal S|=m}}
 \mathfrak R_p^\star(\mathcal H(\mathcal I),\mathcal S).
\end{equation*}
Since the number of candidate measurement sets is finite, at least one optimal set exists. The corresponding optimal value is $\mathfrak R_p^\star\bigl(\mathcal H(\mathcal I),\mathcal S_{m,p}^\star\bigr)$.
This quantity represents the smallest worst-case reconstruction error achievable by jointly optimizing the measurement locations and reconstruction rule under the prior knowledge $\mathcal I$.

If the minimax risk for $\mathcal S_{m,p}^\star$ is attained by some reconstruction rule $\A^\star$, then
$E_p \bigl(\A^\star,\boldsymbol h;\mathcal S_{m,p}^\star\bigr) \leq \mathfrak R_p^\star\bigl(\mathcal H(\mathcal I),\mathcal S_{m,p}^\star\bigr)$ for any $\boldsymbol h\in\mathcal H(\mathcal I).$
This yields a particularly appealing mini-minimax optimality guarantee. By measuring at $\mathcal S_{m,p}^\star$ and using $\A^\star$, the reconstruction error is bounded by $\mathfrak R_p^\star\bigl(\mathcal H(\mathcal I),\mathcal S_{m,p}^\star\bigr)$ for every admissible CGM, including the ground-truth $\boldsymbol h^*$. Moreover, this bound is mini-minimax optimal, in the sense that no other choice of $m$ measurement locations and reconstruction rule can achieve a smaller worst-case error under the same prior knowledge.

\subsection{Challenges in Solving the Mini-Minimax Problem}
\label{sec:mini-minimax-challenges}

Although~\eqref{eq:mini-minimax} provides a precise design objective, solving it directly in realistic propagation environments is challenging for two main reasons.

\begin{itemize}
  \item First, the admissible class $\mathcal H(\mathcal I)$ is generally difficult to characterize. Mapping physical prior knowledge to a complete description of all feasible CGMs requires accounting for multipath propagation, blockage, and parameter uncertainty. These effects induce spatial dependencies across cell locations, so even a propagation model with only a few uncertain parameters can generate a highly complicated class of maps.
  \item Second, even when $\mathcal H(\mathcal I)$ is specified implicitly through a propagation model, evaluating the minimax risk in~\eqref{eq:minimax-risk} for a fixed measurement set $\mathcal S$ remains difficult. It requires a worst-case optimization over all admissible CGMs nested within an optimization over reconstruction rules, resulting in a problem that is generally analytically intractable and computationally demanding.
\end{itemize}

To overcome these difficulties, we consider a tractable relaxation of the problem in~\eqref{eq:mini-minimax}. The key idea is to replace the complicated class of physically admissible CGMs with a larger class characterized by bounds on local spatial variation. This allows the worst-case reconstruction error to be analyzed without explicitly characterizing every physically admissible CGM. By ensuring that the relaxed class contains the original admissible class, the resulting analysis can provide achievable reconstruction-error guarantees under the available prior knowledge. The construction of this relaxed class is presented in the next section.

\section{Outer Relaxation}
\label{sec:prior-model}
This section develops a tractable outer relaxation of the admissible CGM class $\mathcal H(\mathcal I)$. We first introduce a graph representation together with baseline-corrected residuals. Then, we derive local variation bounds from the available prior information. For notational simplicity, we write $\mathcal H=\mathcal H(\mathcal I)$ throughout the remainder of the paper.

\subsection{Graph Representation}
\label{sec:graph-representation}
Following Section~\ref{sec:formulation}, we partition the receiver region on the horizontal plane into $K$ nonoverlapping cells indexed by $\mathcal K=\{1,\ldots,K\}$. The cells may have different sizes and the partition need not be uniform. For each cell $k$, let $\boldsymbol c_k\in\R^2$ denote its center, which serves as the representative spatial location, and let $h_k$ denote a representative channel power gain in dB for that cell. One natural choice is a spatially averaged channel gain within the cell, which can help mitigate small-scale fading.

Given a distance threshold $d_{\mathrm{adj}}>0$, two distinct cells $u$ and $v$ are defined to be adjacent if
$\|\boldsymbol c_u-\boldsymbol c_v\|_2\leq d_{\mathrm{adj}}$.
This induces an undirected spatial graph $G=(\mathcal K,\mathcal E)$ with
\begin{equation*}
 \mathcal E=\bigl\{\{u,v\}:\;u,v\in\mathcal K,\ u\neq v,
 \|\boldsymbol c_u-\boldsymbol c_v\|_2
 \leq d_{\mathrm{adj}}\bigr\}.
\end{equation*}
For convenience, we write $(u,v)\in\mathcal E$ for an undirected edge. Two vertices are connected if there exists a path between them in $G$ and a connected component is a maximal set of mutually connected vertices. Each vertex represents one cell and a CGM $\boldsymbol h\in\R^K$ can be viewed as a real-valued signal on $G$. The measurement set $\mathcal S$ specifies the observed vertices, while the gains at the unmeasured vertices $\mathcal U=\mathcal K\setminus\mathcal S$ are to be reconstructed. Since the graph depends on the representative cell locations, different spatial partitions may induce different edge sets. For simplicity, we adopt a uniform square partition throughout the remainder of this paper.

To characterize channel variation across the graph edges, we introduce a residual representation that separates predictable spatial structure from the remaining variation. Let $\boldsymbol g\in\R^K$ denote a baseline map constructed from prior knowledge to capture predictable effects, such as distance-dependent attenuation. For any admissible CGM $\boldsymbol h\in\mathcal H$, define
\begin{equation*}
 \boldsymbol r=\boldsymbol h-\boldsymbol g,
\end{equation*}
where $r_k$ denotes the deviation of the channel gain in cell $k$ from its baseline value $g_k$.

For a fixed baseline $\boldsymbol g$, $\boldsymbol h$ and $\boldsymbol r$ are in one-to-one correspondence. The corresponding admissible residual class is
\begin{equation*}
 \mathcal H-\boldsymbol g
 =\{\boldsymbol h-\boldsymbol g:\boldsymbol h\in\mathcal H\}.
\end{equation*}
Hence, for a fixed baseline $\boldsymbol g$, the residual class provides an equivalent representation of $\mathcal H$, describing the deviations of admissible CGMs from the baseline.

For each edge $(u,v)\in\mathcal E$, the difference $r_u-r_v$ measures the local residual variation. Given a baseline $\boldsymbol g$, define the tight edge weight as
\begin{equation}
 W_{uv}^{\mathcal H}(\boldsymbol g)
 :=
 \sup_{\boldsymbol h\in\mathcal H}
 |(h_u-h_v)-(g_u-g_v)|.
 \label{eq:tight-edge-weight}
\end{equation}
When finite, $W_{uv}^{\mathcal H}(\boldsymbol g)$ is the smallest upper bound on $|r_u-r_v|$ that holds for every admissible CGM. In particular, assigning these weights to the edges of $G$ yields a weighted spatial graph, where the graph topology specifies spatial adjacency and the edge weights quantify the maximum admissible local residual variation under the chosen baseline.

To interpret the edge weight and its dependence on the baseline, fix an orientation for each undirected edge and define
\begin{align}
 \underline\delta_{uv}&=\inf_{\boldsymbol h\in\mathcal H}(h_u-h_v),&
 \overline\delta_{uv}&=\sup_{\boldsymbol h\in\mathcal H}(h_u-h_v),
 \label{eq:edge-intervals}\\
 \mu^{\mathcal H}_{uv}&=\frac{\underline\delta_{uv}+\overline\delta_{uv}}{2},&
 \rho^{\mathcal H}_{uv}&=\frac{\overline\delta_{uv}-\underline\delta_{uv}}{2}.
 \notag
\end{align}
Assuming finite endpoints, the interval
$[\underline\delta_{uv},\overline\delta_{uv}]$
is the smallest closed interval containing all admissible gain differences along the oriented edge. Its midpoint $\mu^{\mathcal H}_{uv}$ represents the nominal local gain difference, while its half-width $\rho^{\mathcal H}_{uv}$ quantifies the associated uncertainty under the prior knowledge. Reversing the edge orientation gives
$\mu^{\mathcal H}_{vu}=-\mu^{\mathcal H}_{uv}$ and $\rho^{\mathcal H}_{vu}=\rho^{\mathcal H}_{uv}$.

Using these interval bounds, the tight edge weight in~\eqref{eq:tight-edge-weight} can be written as
\begin{equation*}
 \begin{aligned}
 W_{uv}^{\mathcal H}(\boldsymbol g)
 &=\max_{\delta\in\{\underline\delta_{uv},\overline\delta_{uv}\}}
   |\delta-(g_u-g_v)|\\
 &=\rho^{\mathcal H}_{uv}+|g_u-g_v-\mu^{\mathcal H}_{uv}|.
 \end{aligned}
\end{equation*}
This expression separates $W_{uv}^{\mathcal H}(\boldsymbol g)$ into the intrinsic uncertainty $\rho^{\mathcal H}_{uv}$, which is independent of the baseline, and the mismatch between the baseline difference $g_u-g_v$ and the interval midpoint $\mu^{\mathcal H}_{uv}$. The baseline $\boldsymbol g$ is a deterministic reference constructed from prior knowledge and need not itself belong to $\mathcal H$. Its role is to capture predictable spatial variation and thereby reduce the residual variation represented by the edge weights. Without baseline correction, i.e., for $\boldsymbol g=\boldsymbol 0$, the weight becomes
$W_{uv}^{\mathcal H}(\boldsymbol 0)=\rho^{\mathcal H}_{uv}+|\mu^{\mathcal H}_{uv}|$,
which accounts for both the nominal local variation and its uncertainty. In contrast, on an individual edge, choosing $g_u-g_v=\mu^{\mathcal H}_{uv}$ eliminates the mismatch term and reduces the weight to its minimum possible value $\rho^{\mathcal H}_{uv}$. Thus, baseline correction removes predictable local variation from the edge weights, leaving only the uncertainty that cannot be explained by the baseline.

In summary, for a given baseline $\boldsymbol g$, the spatial graph $ G=(\mathcal K,\mathcal E)$ equipped with the edge weights $\boldsymbol W^{\mathcal H}(\boldsymbol g)$ defines a weighted spatial graph. Its topology captures spatial adjacency, while its edge weights quantify the maximum residual variation permitted by the prior knowledge between neighboring cells. This representation provides the basis for constructing a tractable outer relaxation of the admissible CGM class in the next subsection.

\subsection{Relaxed Class}
\label{sec:relaxed-class}
As discussed in Section~\ref{sec:mini-minimax-challenges}, the admissible class $\mathcal H$ is generally difficult to characterize and optimize over in realistic propagation environments. To make worst-case reconstruction-error analysis tractable, we replace the equivalent residual class $\mathcal H-\boldsymbol g$ with an outer relaxation characterized by local variation bounds on the graph.

Specifically, for a fixed baseline $\boldsymbol g$, let $\boldsymbol W^{\mathcal H}(\boldsymbol g)$ collect the finite tight edge weights. Using only these local residual-difference constraints, we define
\begin{equation*}
 \begin{aligned}
 &\mathcal F_G\!\left(\boldsymbol W^{\mathcal H}(\boldsymbol g)\right)
 =\bigl\{\boldsymbol r\in\R^K:\\
 &\qquad |r_u-r_v|\leq W_{uv}^{\mathcal H}(\boldsymbol g),
 \ \forall (u,v)\in\mathcal E\bigr\}.
 \end{aligned}
\end{equation*}
By the definition of $W_{uv}^{\mathcal H}(\boldsymbol g)$, every residual $\boldsymbol h-\boldsymbol g$ with $\boldsymbol h\in\mathcal H$ belongs to this class. Thus, we have
\begin{equation}
 \mathcal H
 \subseteq
 \boldsymbol g+\mathcal F_G\!\left(\boldsymbol W^{\mathcal H}(\boldsymbol g)\right).
 \label{eq:class-inclusion}
\end{equation}
One can see that the relaxed class contains every CGM consistent with the prior knowledge, including the unknown ground truth. Moreover, for each edge $(u,v)$, $W_{uv}^{\mathcal H}(\boldsymbol g)$ is the smallest value that guarantees
$|r_u-r_v|\leq W_{uv}^{\mathcal H}(\boldsymbol g)$
for every admissible CGM. The inclusion in~\eqref{eq:class-inclusion} may nevertheless be strict, since the relaxed class can contain graph signals that satisfy all edgewise bounds but are not physically admissible.

Obtaining the tight weights in practice, however, requires evaluating worst-case gain differences over the full admissible class $\mathcal H$, or equivalently determining the exact interval endpoints in~\eqref{eq:edge-intervals}. These extrema can be difficult to compute or estimate reliably for a complex propagation model. We therefore also consider finite conservative weights $\boldsymbol W(\boldsymbol g)=\left(W_{uv}(\boldsymbol g)\right)_{(u,v)\in\mathcal E}$ satisfying $W_{uv}(\boldsymbol g)\geq W_{uv}^{\mathcal H}(\boldsymbol g)$ on every edge. They provide valid residual bounds since
\begin{equation*}
 |r_u-r_v|\leq W_{uv}^{\mathcal H}(\boldsymbol g)\leq W_{uv}(\boldsymbol g),~
 \forall\,\boldsymbol h\in\mathcal H,\ (u,v)\in\mathcal E.
\end{equation*}
Replacing the tight weights by these upper bounds gives
\begin{equation}
 \begin{aligned}
 \F_G \left(\boldsymbol W (\boldsymbol g) \right)
 =\bigl\{\boldsymbol r\in\R^K:\;&|r_u-r_v|\leq W_{uv}(\boldsymbol g),\\
 &\forall\,(u,v)\in\mathcal E\bigr\},
 \end{aligned}
 \label{eq:conservative-edge-class}
\end{equation}
and consequently
\begin{equation}
 \mathcal H
 \subseteq\boldsymbol g+\F_G\!\left(\boldsymbol W^{\mathcal H}(\boldsymbol g)\right)
 \subseteq\boldsymbol g+\F_G \left(\boldsymbol W (\boldsymbol g) \right) .
 \label{eq:conservative-inclusion}
\end{equation}
Accordingly, the subsequent analysis is developed for the general class $\F_G(\boldsymbol W(\boldsymbol g))$, encompassing both the tight-weight relaxation and those based on valid conservative upper bounds.


\section{Worst-Case Reconstruction Guarantees}\label{sec:guarantees}
This section derives a tractable reconstruction-error upper bound based on the relaxed class $\boldsymbol g+\F_G(\boldsymbol W(\boldsymbol g))$. For a fixed baseline $\boldsymbol g$, we first characterize how the edge weights $\boldsymbol W(\boldsymbol g)$ induce weighted graph distances and determine measurement coverage. We then derive the exact minimax risk of the relaxed class for a given measurement set and construct a reconstruction rule that attains it. Finally, we optimize the baseline $\boldsymbol g$ to tighten this bound, yielding the measurement-location selection criterion used in Section~\ref{sec:selection}.


\subsection{Weighted Graph Distances and Coverage}
\label{sec:weighted-coverage}
Recall that $\mathcal S$ denotes the set of measured cells, $\mathcal K=\{1,\ldots,K\}$ indexes all cells, and $\mathcal U=\mathcal K\setminus\mathcal S$ denotes the unmeasured cells. For a fixed baseline $\boldsymbol g$ and $s \in \mathcal{S}$, each measured gain $h_s$ determines the corresponding residual $r_s=h_s-g_s$, while the edge constraints in~\eqref{eq:conservative-edge-class} bound only the residual variation between neighboring cells. To assess how effectively a measurement set constrains the unmeasured residuals, we therefore need to determine how these local bounds propagate measurement information across the graph. Along any graph path, the edge bounds accumulate to provide a bound on the residual difference between its endpoints. This naturally leads to a weighted graph distance defined by the smallest accumulated bound over all connecting paths. The distances from the unmeasured cells to the measurement set can then be aggregated into a coverage measure, which quantifies how effectively the selected measurements constrain the residual map over the entire CGM.

Recall that $\boldsymbol W(\boldsymbol g)$ denotes the collection of finite nonnegative edge weights. Throughout this subsection and the next, we write $\boldsymbol W=\boldsymbol W(\boldsymbol g)$ with the baseline $\boldsymbol g$ fixed. For $k,l\in\mathcal K$, define the weighted graph distance between cells $k$ and $l$ as
\begin{equation}
  D_W(k,l)
  =
  \min_{\mathcal P:k\leadsto l}
  \sum_{(u,v)\in\mathcal P}W_{uv},
  \label{eq:weighted-distance}
\end{equation}
and the distance from cell $k$ to the measurement set as
\begin{equation}
  d_W(k,\mathcal S)
  =
  \min_{s\in\mathcal S}D_W(k,s),
  \label{eq:distance-to-measurement-set}
\end{equation}
where $\mathcal P:k\leadsto l$ denotes a path connecting $k$ and $l$. We set $D_W(k,k)=0$ and $D_W(k,l)=\infty$ when no such path exists. Since the edge weights are nonnegative, these distances can be computed efficiently using Dijkstra's algorithm~\cite{dijkstra1959note}.

For any $\boldsymbol r\in\F_G(\boldsymbol W)$, summing the edgewise constraints along a path and minimizing over all connecting paths yields
\begin{equation}
 |r_k-r_l|\leq D_W(k,l).
 \label{eq:path-residual-bound}
\end{equation}
Thus, $D_W(k,l)$ gives the smallest pathwise bound on the residual difference between cells $k$ and $l$. In particular, for a measured residual $r_s=h_s-g_s$, $D_W(k,s)$ bounds the uncertainty in the residual at an unmeasured cell $k$, while $d_W(k,\mathcal S)$ gives the smallest such bound over all measured cells.

To aggregate these cellwise bounds over the unmeasured set using the same normalization as in~\eqref{eq:map-error}, we define the coverage measure
\begin{equation}
 \begin{aligned}
 B_{p,W}(\mathcal S)
 =\begin{cases}
 \displaystyle\left(\frac{1}{|\mathcal U|}
 \sum_{k\in\mathcal U}d_W(k,\mathcal S)^p\right)^{\frac{1}{p}},
 &1\leq p<\infty,\\[1ex]
 \displaystyle\max_{k\in\mathcal U}d_W(k,\mathcal S),
 &p=\infty.
 \end{cases}
 \end{aligned}
 \label{eq:coverage}
\end{equation}
For $1\leq p<\infty$, $B_{p,W}(\mathcal S)$ is the normalized $\ell_p$ aggregate of the distances from unmeasured cells to the measurement set, while for $p=\infty$ it is their maximum. Since all edge weights are finite, $B_{p,W}(\mathcal S)$ is finite if and only if every connected component of $G$ contains at least one measured cell. Importantly, $B_{p,W}(\mathcal S)$ depends only on the edge weights and the measurement locations and can therefore be evaluated before any measurement values are observed.

\subsection{Exact Minimax Risk}
\label{sec:exact-minimax}
Recall from Section~\ref{sec:problem-formulation} that, for a prescribed measurement set $\mathcal S$, the worst-case risk $\mathfrak R_p$ is the supremum of the reconstruction error $E_p$ over the admissible CGM class, while the minimax risk $\mathfrak R_p^\star$ is obtained by minimizing this worst-case risk over all reconstruction rules. Thus, $\mathfrak R_p^\star$ characterizes the best worst-case reconstruction performance achievable for a given measurement set.

We now apply this notion to the relaxed class $\boldsymbol g+\F_G(\boldsymbol W)$ with $\boldsymbol g$ and $\mathcal S$ fixed. The following theorem shows that its minimax risk is exactly equal to the coverage bound $B_{p,W}(\mathcal S)$ shown in~\eqref{eq:coverage}.


\begin{theorem}[Exact minimax risk]
\label{thm:fixed-set}
Suppose that $\boldsymbol W(\boldsymbol g)$ has finite and nonnegative edge weights. For any measurement set $\mathcal S\subseteq\mathcal K$ satisfying $1\leq|\mathcal S|<K$, if $\mathcal S$ intersects every connected component of $G$, then, for every $1\leq p\leq\infty$,
\begin{equation}
 \mathfrak R_p^\star\bigl(\boldsymbol g+\F_G(\boldsymbol W),\mathcal S\bigr)
 =
 B_{p,W}(\mathcal S).
 \label{eq:exact-risk}
\end{equation}
If any connected component of $G$ contains no measured cell, then the minimax risk is infinite.
\end{theorem}
\begin{IEEEproof}
See Appendix~\ref{app:fixed-set}.
\end{IEEEproof}

The minimax risk $B_{p,W}(\mathcal S)$ is attained by a baseline-corrected weighted nearest-neighbor (WNN) reconstruction rule based on the graph distance $D_W$. We denote this rule by
$\A_{\mathcal S}^{\mathrm{WNN},\boldsymbol g}:\R^{|\mathcal S|}\to\R^K$,
which maps the measured gains $M_{\mathcal S}\boldsymbol h^*$ to the estimate
$\widehat{\boldsymbol h}
=\A_{\mathcal S}^{\mathrm{WNN},\boldsymbol g}(M_{\mathcal S}\boldsymbol h^*)$.

For each $k\in\mathcal K$, choose a nearest measured cell $s(k)\in\argmin_{s\in\mathcal S}D_W(k,s)$.
We set $s(k)=k$ for $k\in\mathcal S$ and use a fixed tie-breaking rule otherwise. The reconstructed gain at cell $k$ is then
\begin{equation}
 \widehat h_k
 =
 g_k+h_{s(k)}-g_{s(k)}.
 \label{eq:wnn}
\end{equation}
Thus, the measured residual $h_{s(k)}-g_{s(k)}$ is assigned to cell $k$ and added to its baseline value $g_k$. By~\eqref{eq:path-residual-bound}, for every
$\boldsymbol h\in\boldsymbol g+\F_G(\boldsymbol W)$, it holds that
$ |\widehat h_k-h_k|  \leq d_W(k,\mathcal S)$ for any $k\in\mathcal U.$
Aggregating these pointwise bounds over $\mathcal U$ according to~\eqref{eq:map-error} yields
\begin{equation*}
  E_p
 \bigl(
 \A_{\mathcal S}^{\mathrm{WNN},\boldsymbol g},
 \boldsymbol h;\mathcal S
 \bigr)
 \leq
 B_{p,W}(\mathcal S).
\end{equation*}

Theorem~\ref{thm:fixed-set} shows that $B_{p,W}(\mathcal S)$ is the exact minimax reconstruction error for the relaxed class. It is attained by the WNN rule and no reconstruction rule can achieve a smaller worst-case error over that class. If the edge weights are valid for $\mathcal H$, then by~\eqref{eq:conservative-inclusion}, the WNN rule also guarantees
$E_p\leq B_{p,W}(\mathcal S)$
for every physically admissible CGM, including the unknown ground-truth CGM. This bound need not be tight for the original class, since the relaxation may include additional graph signals that are not physically admissible. Thus, exact minimax optimality holds for the relaxed class, while $B_{p,W}(\mathcal S)$ serves as an achievable upper bound for the original admissible class.

\subsection{Optimal Baseline Correction}
\label{sec:optimal-baseline}
We now optimize the baseline $\boldsymbol g$ while keeping the measurement set $\mathcal S$ fixed. For each oriented edge $(u,v)\in\mathcal E$, let $[a_{uv},b_{uv}]$ be a finite conservative interval for the gain difference $h_u-h_v$, satisfying $[\underline\delta_{uv},\overline\delta_{uv}]\subseteq[a_{uv},b_{uv}]$. These intervals are constructed from prior knowledge and remain fixed during baseline optimization. Define their midpoint and half-width as
\begin{equation}
 \mu_{uv}
 =
 \frac{a_{uv}+b_{uv}}{2},
 \qquad
 \rho_{uv}
 =
 \frac{b_{uv}-a_{uv}}{2}.
 \label{eq:interval-midpoint-radius}
\end{equation}
For the reverse orientation, we set
$\mu_{vu}=-\mu_{uv}$ and
$\rho_{vu}=\rho_{uv}$.
The corresponding conservative residual edge weight is
\begin{equation}
 W_{uv}(\boldsymbol g)
 =
 \rho_{uv}
 +
 |g_u-g_v-\mu_{uv}|.
 \label{eq:interval-residual-envelope}
\end{equation}
Under the interval containment assumption, these weights satisfy
$W_{uv}(\boldsymbol g)\geq W_{uv}^{\mathcal H}(\boldsymbol g)$
for every edge and baseline. The baseline optimization result below holds for arbitrary finite edge-difference intervals, while interval containment ensures that the resulting bound provides an achievable reconstruction-error guarantee for $\mathcal H$.

Let $\boldsymbol\rho=(\rho_{uv})_{(u,v)\in\mathcal E}$ denote the vector of interval half-widths. Define $D_{\rho}$, $d_{\rho}$, and $B_{p,\rho}$ according to~\eqref{eq:weighted-distance}, \eqref{eq:distance-to-measurement-set}, and~\eqref{eq:coverage}, respectively.
The following theorem shows that, for a fixed measurement set $\mathcal S$, minimizing the coverage bound over the baseline yields $B_{p,\rho}(\mathcal S)$. It also provides a shortest-path-forest construction of a baseline that attains this minimum simultaneously for all $1\leq p\leq\infty$.

\begin{theorem}[Optimal baseline correction]
\label{thm:baseline}
Suppose that $\boldsymbol W(\boldsymbol g)$ has finite and nonnegative edge weights. For any measurement set $\mathcal S\subseteq\mathcal K$ satisfying $1\leq|\mathcal S|<K$, if $\mathcal S$ intersects every connected component of $G$, then, for every $1\leq p\leq\infty$,
\begin{equation}
 \min_{\boldsymbol g\in\R^K}
 B_{p,W(\boldsymbol g)}(\mathcal S)
 =
 B_{p,\rho}(\mathcal S).
 \label{eq:optimal-baseline}
\end{equation}
A minimizing baseline can be constructed from a $\boldsymbol\rho$-weighted shortest-path forest $\mathcal T$ rooted at $\mathcal S$. Moreover, the same baseline is optimal for every $p$. If any connected component contains no measured cell, then
$B_{p,W(\boldsymbol g)}(\mathcal S)=\infty$
for every $\boldsymbol g$.
\end{theorem}

\begin{IEEEproof}
See Appendix~\ref{app:baseline}.
\end{IEEEproof}

\begin{remark}
\label{rem:shortest-path-forest}
A \emph{forest} is an undirected acyclic graph whose connected components are trees~\cite[Sec.~1.5]{diestel2017graph}. A $\boldsymbol\rho$-weighted \emph{shortest-path forest} $\mathcal T=(\mathcal K,\mathcal E(\mathcal T))$ rooted at $\mathcal S$ is a spanning subgraph of $G$ in which each tree contains exactly one measured cell as its root. The unique path from any cell $k$ to its root has total weight $d_{\rho}(k,\mathcal S)$.
\end{remark}

To construct an optimal baseline, choose a $\boldsymbol\rho$-weighted shortest-path forest $\mathcal T$ rooted at $\mathcal S$, as defined in Remark~\ref{rem:shortest-path-forest}. Set
\begin{equation}
 g_s=0,\qquad s\in\mathcal S,
 \label{eq:forest-root-values}
\end{equation}
and, following the fixed edge orientations, assign the remaining baseline values so that
\begin{equation}
 g_u-g_v=\mu_{uv},
 \qquad (u,v)\in\mathcal E(\mathcal T).
 \label{eq:forest-baseline}
\end{equation}
Since $\mathcal T$ is a forest with exactly one measured root per tree, these assignments uniquely determine a baseline. The interval midpoints need not be consistent around cycles in the original graph, since they are matched only along the forest edges. Although the weights on other edges may exceed $\rho_{uv}$, the construction ensures
$d_{W(\boldsymbol g)}(k,\mathcal S)=d_{\rho}(k,\mathcal S)$
for every $k\in\mathcal K$, thereby attaining the minimum in~\eqref{eq:optimal-baseline}. In particular, this does not require $\boldsymbol W(\boldsymbol g)=\boldsymbol\rho$ throughout the graph or imply
$\mathcal H\subseteq\boldsymbol g+\F_G(\boldsymbol\rho)$.
When the intervals coincide with the exact admissible edge-difference intervals, the construction also applies to the tight weights $\boldsymbol W^{\mathcal H}(\boldsymbol g)$, resulting in $B_{p,\rho^{\mathcal H}}(\mathcal S)$.

Combining Theorems~\ref{thm:fixed-set} and~\ref{thm:baseline}, the joint optimization over the measurement set and the baseline reduces to
\begin{equation}
 \begin{aligned}
 \min_{\substack{\mathcal S\subseteq\mathcal K\\|\mathcal S|=m}}
 \min_{\boldsymbol g\in\R^K}
 \mathfrak R_p^\star\!\left(
 \boldsymbol g+\F_G\!\left(\boldsymbol W(\boldsymbol g)\right),
 \mathcal S\right)
 =
 \min_{\substack{\mathcal S\subseteq\mathcal K\\|\mathcal S|=m}}
 B_{p,\rho}(\mathcal S).
 \end{aligned}
 \label{eq:joint-design}
\end{equation}
Here, the minimax risk $\mathfrak R_p^\star$ already incorporates the optimization over reconstruction rules. Thus, the joint design reduces to minimizing a computable coverage bound that depends only on the interval half-widths and measurement locations, without requiring any observed measurement values.

For any measurement set $\mathcal S$ intersecting every connected component, an optimal baseline can be constructed as in Theorem~\ref{thm:baseline}, together with the corresponding WNN reconstruction rule. If the edge-difference intervals contain all admissible gain differences, then $\mathcal H\subseteq\boldsymbol g+\F_G(\boldsymbol W(\boldsymbol g))$, and this rule satisfies
\begin{equation}
 \sup_{\boldsymbol h\in\mathcal H}
 E_p\!\left(
 \A_{\mathcal S}^{\mathrm{WNN},\boldsymbol g},
 \boldsymbol h;\mathcal S\right)
 \leq
 B_{p,\rho}(\mathcal S).
 \label{eq:physical-guarantee}
\end{equation}
One can see that $B_{p,\rho}(\mathcal S)$ serves as both the exact minimax risk of the relaxed class under an optimal baseline and an achievable worst-case error bound for the original admissible class when the intervals are valid. Although minimizing this bound does not necessarily solve the original mini-minimax problem, it provides a computable criterion for measurement-location selection and measurement-budget determination before data acquisition.

\begin{remark}\label{rem:noise}
Suppose that the measurements are corrupted by bounded additive noise so that $y_s=h_s+\eta_s$ with $|\eta_s|\leq\delta$ for every $s\in\mathcal S$. If the prior edge-difference intervals are valid, the WNN rule constructed using the optimized baseline satisfies $ |\widehat h_k-h_k| \leq d_\rho(k,\mathcal S)+\delta$ for any $k\in\mathcal U$. Consequently, for $1\leq p<\infty$,
\begin{equation*}
 E_p
 \leq
 \left(
 \frac{1}{|\mathcal U|}
 \sum_{k\in\mathcal U}
 [d_\rho(k,\mathcal S)+\delta]^p
 \right)^{1/p} \leq B_{p,\rho}(\mathcal S)+\delta,
\end{equation*}
where the second inequality follows from Minkowski's inequality~\cite[Sec.~2.11]{hardy1952inequalities}. Similarly,
$E_\infty\leq B_{\infty,\rho}(\mathcal S)+\delta$.
Thus, the proposed reconstruction-error guarantee extends naturally to uniformly bounded measurement noise. Nevertheless, our main analysis focuses on noiseless measurements to isolate the intrinsic uncertainty arising from incomplete prior knowledge and limited observations.
\end{remark}

\section{Measurement Location Selection}
\label{sec:selection}
Section~\ref{sec:guarantees} establishes $B_{p,\rho}(\mathcal S)$ as a computable criterion for measurement-location selection. It gives an achievable reconstruction-error guarantee for the original admissible class. Following~\eqref{eq:joint-design}, we aim to select $m$ measurement locations that minimize $B_{p,\rho}(\mathcal S)$ over the $\binom{K}{m}$ candidate sets. However, this combinatorial optimization problem is NP-hard on general graphs for every fixed $1\leq p\leq\infty$ when $m$ is part of the input~\cite{feldmann2019kcenter}. We therefore develop a practical greedy algorithm and subsequently analyze its computational complexity.

\subsection{Greedy Selection and Swap Refinement}
Algorithm~\ref{alg:selection} seeks to select $m$ measurement locations with a small baseline-optimized minimax risk $B_{p,\rho}(\mathcal S)$ for the relaxed class. The procedure consists of component-aware initialization, greedy measurement additions, and local swap refinement. Since the selection criterion depends only on the graph and prior-derived edge-difference intervals, the entire procedure can be performed before any channel measurements are acquired.

The algorithm first identifies the connected components $\mathcal C_1,\ldots,\mathcal C_c$ of $G$ using $\operatorname{Components}(G)$. A finite coverage bound requires the measurement set to intersect every connected component. If the prescribed budget $m$ is smaller than $c$, no measurement set of size $m$ can satisfy this condition. Otherwise, the algorithm proceeds to initialize the measurement set by selecting one location from each component.

To evaluate candidate measurement locations, we compute the pairwise weighted shortest-path distances using $\operatorname{Dijkstra}(G,\boldsymbol\rho)$, which runs Dijkstra's algorithm~\cite{dijkstra1959note} from each cell using edge weights $\rho_{uv}$. This yields the distance table $\bigl(D_{\rho}(k,l)\bigr)_{k,l\in\mathcal K}$ defined in~\eqref{eq:weighted-distance}.

Using this table, we initialize the set by selecting one cell from each connected component $\mathcal C_i$ according to
\begin{equation}
 s_i\in\argmin_{v\in\mathcal C_i}
 \bigl\|\bigl(D_{\rho}(k,v)\bigr)_{k\in\mathcal C_i}\bigr\|_p.
 \label{eq:component-seed}
\end{equation}
For $1\leq p<\infty$, this criterion minimizes the sum of the $p$th powers of the distances within the component. For $p=\infty$, it minimizes the maximum distance. Each selected cell minimizes the single-measurement coverage criterion within its component. For a singleton component, its only cell is selected. The resulting initial set $\mathcal S=\{s_1,\ldots,s_c\}$ contains exactly $c$ measurements and ensures finite coverage of the entire graph.

The greedy stage selects the remaining $m-c$ measurement locations by minimizing the coverage bound at each iteration. For each candidate $v\in\mathcal K\setminus\mathcal S$, the distances to the enlarged measurement set can be updated using the precomputed distance table as
\begin{equation*}
 d_{\rho}(k,\mathcal S\cup\{v\})
 =
 \min\!\left\{
 d_{\rho}(k,\mathcal S),
 D_{\rho}(k,v)
 \right\}.
\end{equation*}
The corresponding bound $B_{p,\rho}(\mathcal S\cup\{v\})$ is then evaluated according to~\eqref{eq:coverage}. The candidate yielding the smallest bound is added to $\mathcal S$ and the procedure repeats until $|\mathcal S|=m$.

\begin{algorithm}[t]
\caption{Greedy selection with swap refinement}
\label{alg:selection}
\renewcommand{\algorithmiccomment}[1]{\hfill\(\triangleright\)\,\textit{#1}}
\begin{algorithmic}
\STATE{Input: $G$, $\boldsymbol\rho$, $p$, $m$, $\epsilon$, and $T$.}
\STATE{$(\mathcal C_1,\ldots,\mathcal C_c)\gets\operatorname{Components}(G)$.}
\IF{$m<c$}
\STATE{\textbf{return} ``no finite bound''.}
\ENDIF
\STATE{$D_{\rho}\gets\operatorname{Dijkstra}(G,\boldsymbol\rho)$.}
\FOR[Seed each component]{$i=1,\ldots,c$}
\STATE{Choose $s_i$ according to~\eqref{eq:component-seed}.}
\ENDFOR
\STATE{$\mathcal S\gets\{s_1,\ldots,s_c\}$.}
\WHILE[Greedy additions]{$|\mathcal S|<m$}
\STATE{$v\gets\underset{v\in\mathcal K\setminus\mathcal S}{\argmin}\,B_{p,\rho}(\mathcal S\cup\{v\})$.}
\STATE{$\mathcal S\gets\mathcal S\cup\{v\}$.}
\ENDWHILE
\FOR[Preserve coverage]{$t=1,\ldots,T$}
\STATE{$(u^*,v^*)\gets\underset{\text{feasible }(u,v)}{\argmin}\,B_{p,\rho}(\mathcal S^{u\to v})$.}
\STATE{$\Delta\gets B_{p,\rho}(\mathcal S)-B_{p,\rho}(\mathcal S^{u^*\to v^*})$.}
\IF{$\Delta\leq\epsilon\max\{1,B_{p,\rho}(\mathcal S)\}$}
\STATE{\textbf{break}.}
\ENDIF
\STATE{$\mathcal S\gets\mathcal S^{u^*\to v^*}$.}
\ENDFOR
\STATE{Output: $\widehat{\mathcal S}_{m,p}\gets\mathcal S$.}
\end{algorithmic}
\end{algorithm}

Finally, local swap refinement seeks to further reduce the coverage bound while preserving the measurement budget~\cite{arya2004local}. Replacing a selected cell $u\in\mathcal S$ with an unselected cell $v\in\mathcal K\setminus\mathcal S$ yields
$\mathcal S^{u\to v}=(\mathcal S\setminus\{u\})\cup\{v\}$.
A swap is feasible only if every connected component remains covered. If $u$ is the sole measurement in its component, $v$ must belong to the same component. Otherwise, $v$ may be selected from any component.


In each refinement pass, all feasible swaps are evaluated, and a pair $(u^\star,v^\star)$ minimizing $B_{p,\rho}(\mathcal S^{u\to v})$ is selected. The corresponding reduction in the coverage bound is
\begin{equation*}
 \Delta
 =
 B_{p,\rho}(\mathcal S)
 -
 B_{p,\rho}(\mathcal S^{u^\star\to v^\star}).
\end{equation*}
The swap is accepted if
$\Delta>\epsilon\max\{1,B_{p,\rho}(\mathcal S)\}$,
where $\epsilon\geq0$ is a prescribed improvement tolerance. Otherwise, the refinement terminates. The number of refinement passes is limited to $T$. Each accepted swap strictly decreases the coverage bound while preserving component coverage. The final measurement set, denoted by $\widehat{\mathcal S}_{m,p}$, contains exactly $m$ cells. After measurement-location selection, a $\boldsymbol\rho$-weighted shortest-path forest rooted at $\widehat{\mathcal S}_{m,p}$ is constructed. The corresponding optimal baseline is obtained using~\eqref{eq:forest-baseline} and~\eqref{eq:forest-root-values} for subsequent WNN reconstruction.

\subsection{Computational Complexity}
Assume that the prior intervals are available and $p$ is fixed. Identifying the $c$ connected components takes $\mathcal O(K+|\mathcal E|)$ time and the algorithm terminates if $m<c$. Otherwise, computing all pairwise weighted distances using Dijkstra's algorithm requires $\mathcal O\!\left(K(|\mathcal E|+K)\log K\right)$ time. Component initialization costs $\mathcal O(K^2)$, while the $m-c$ greedy additions require $\mathcal O((m-c)K^2)$ using the precomputed distances. Each swap-refinement pass evaluates at most $m(K-m)$ candidates, each in $\mathcal O(K)$ time, giving $\mathcal O(TKm(K-m))$ for at most $T$ passes. Constructing the final shortest-path forest and baseline requires $\mathcal O((|\mathcal E|+K)\log K)$ time. Hence, the overall offline time complexity is
\begin{equation*}
  \mathcal O\!\left(K(|\mathcal E|+K)\log K+(m-c+1)K^2+TKm(K-m)\right)
\end{equation*}
with storage complexity $\mathcal O(K^2+|\mathcal E|)$. Once the measurements are acquired, WNN reconstruction requires only $\mathcal O(K)$ time using the precomputed baseline and root assignments.

\section{Effects of Empirical Edge Weights}
\label{sec:weight-estimation}
In practice, edge-difference intervals can be difficult to estimate accurately and the estimated intervals may fail to contain all admissible gain differences. Such estimation errors can affect the computed coverage bounds and selected measurement locations, potentially invalidating the associated worst-case reconstruction-error guarantees. This section analyzes how interval-estimation errors affect coverage bounds and measurement-location selection and establishes conditions under which valid reconstruction-error guarantees can still be obtained.

\subsection{Fixed Measurement Locations}
\label{sec:empirical-fixed}
Recall that $\mu_{uv}^{\mathcal H}$ and $\rho_{uv}^{\mathcal H}$ denote the midpoint and half-width of the tight edge-difference interval over $\mathcal H$. The conservative interval defined in~\eqref{eq:interval-midpoint-radius} has midpoint $\mu_{uv}$ and half-width $\rho_{uv}$ and contains the tight interval, implying $\rho_{uv}\geq\rho_{uv}^{\mathcal H}$. Let $\widehat\mu_{uv}$ and $\widehat\rho_{uv}$ denote estimated interval parameters, which need not define intervals containing all admissible gain differences. The corresponding estimated residual weights are obtained from~\eqref{eq:interval-residual-envelope} by replacing $(\mu_{uv},\rho_{uv})$ with $(\widehat\mu_{uv},\widehat\rho_{uv})$.

For a fixed measurement set $\mathcal S$ intersecting every connected component, Theorem~\ref{thm:baseline} gives the baseline-optimized coverage bounds $B_{p,\rho^{\mathcal H}}(\mathcal S)$ and $B_{p,\widehat\rho}(\mathcal S)$ for the tight and estimated intervals, respectively. The former provides an achievable worst-case reconstruction-error guarantee for $\mathcal H$, whereas the latter is guaranteed to do so when the estimated intervals contain all admissible gain differences. The following theorem quantifies how estimation errors in the interval half-widths affect these optimized coverage bounds.

\begin{theorem}[Coverage bound stability]
\label{thm:empirical-fixed}
Let $\mathcal S$ be a fixed measurement set intersecting every connected component of $G$. Suppose that constants $0<\kappa_{\min}\leq\kappa_{\max}<\infty$ satisfy
$\kappa_{\min}\rho_{uv}^{\mathcal H} \leq\widehat\rho_{uv} \leq \kappa_{\max}\rho_{uv}^{\mathcal H}$
for every $(u,v)\in\mathcal E$. Then, for every $1\leq p\leq\infty$, the optimized coverage bounds satisfy
\begin{equation}
 \kappa_{\min}B_{p,\rho^{\mathcal H}}(\mathcal S)
 \leq B_{p,\widehat\rho}(\mathcal S)
 \leq\kappa_{\max}B_{p,\rho^{\mathcal H}}(\mathcal S).
 \label{eq:empirical-bound-comparison}
\end{equation}
\end{theorem}
\begin{IEEEproof}
Summing the assumed edgewise inequalities along paths and minimizing over all connecting paths yields
$\kappa_{\min}D_{\rho^{\mathcal H}}(k,l)\leq D_{\widehat\rho}(k,l)\leq\kappa_{\max}D_{\rho^{\mathcal H}}(k,l)$
for cells $k,l$ in the same connected component. Minimizing over measured cells gives the corresponding inequalities for the distances to the measurement set. Aggregating these distances according to~\eqref{eq:coverage} proves~\eqref{eq:empirical-bound-comparison}.
\end{IEEEproof}

If the half-widths are overestimated by at most a relative fraction $\varepsilon\geq0$, setting $(\kappa_{\min},\kappa_{\max})=(1,1+\varepsilon)$ yields
\begin{equation*}
  0\leq B_{p,\widehat\rho}(\mathcal S)-B_{p,\rho^{\mathcal H}}(\mathcal S)
\leq\varepsilon B_{p,\rho^{\mathcal H}}(\mathcal S).
\end{equation*}
If they are underestimated by at most $0\leq\varepsilon<1$, setting $(\kappa_{\min},\kappa_{\max})=(1-\varepsilon,1)$ gives
\begin{equation}
B_{p,\widehat\rho}(\mathcal S) \leq B_{p,\rho^{\mathcal H}}(\mathcal S) \leq\frac{B_{p,\widehat\rho}(\mathcal S)}{1-\varepsilon}.
\label{equ:bounds}
\end{equation}

\subsection{Optimized Measurement Locations}
\label{sec:empirical-selection}
We now consider the effect of interval-estimation errors on measurement-location selection by comparing the tight admissible half-widths $\boldsymbol\rho^{\mathcal H}$ with their empirical estimates $\widehat{\boldsymbol\rho}$. Assume that $c\leq m<K$, where $c$ is the number of connected components of $G$. An optimal measurement set under the tight half-widths satisfies
\begin{equation*}
 \mathcal S^{\star}\in
 \argmin_{\substack{\mathcal S\subseteq\mathcal K\\|\mathcal S|=m}}
 B_{p,\rho^{\mathcal H}}(\mathcal S).
\end{equation*}
Similarly, an optimal measurement set under the empirical half-widths satisfies
\begin{equation*}
 \widehat{\mathcal S}\in
 \argmin_{\substack{\mathcal S\subseteq\mathcal K\\|\mathcal S|=m}}
 B_{p,\widehat\rho}(\mathcal S).
\end{equation*}
The following theorem compares the corresponding optimal coverage bounds and evaluates $\widehat{\mathcal S}$ under the tight admissible half-widths, thereby quantifying the degradation in the achievable worst-case error bound caused by measurement-location selection based on empirical estimates.

\begin{theorem}[Measurement-selection stability]
\label{thm:empirical-selection}
Suppose that $0<\kappa_{\min}\leq\kappa_{\max}<\infty$ and
$\kappa_{\min}\rho_{uv}^{\mathcal H} \leq\widehat\rho_{uv} \leq\kappa_{\max}\rho_{uv}^{\mathcal H}$
for every $(u,v)\in\mathcal E$. Then, for every $1\leq p\leq\infty$, the optimal coverage values satisfy
\begin{equation}
 \kappa_{\min}B_{p,\rho^{\mathcal H}}(\mathcal S^{\star})
 \leq B_{p,\widehat\rho}(\widehat{\mathcal S})
 \leq \kappa_{\max}B_{p,\rho^{\mathcal H}}(\mathcal S^{\star}).
 \label{eq:optimal-bound-comparison}
\end{equation}
Moreover, the coverage bound at the empirically selected locations, evaluated using the tight admissible half-widths, satisfies
\begin{equation}
 B_{p,\rho^{\mathcal H}}(\mathcal S^{\star})
 \leq B_{p,\rho^{\mathcal H}}(\widehat{\mathcal S})
 \leq
 \frac{\kappa_{\max}}{\kappa_{\min}}
 B_{p,\rho^{\mathcal H}}(\mathcal S^{\star}).
 \label{eq:empirical-selection-loss}
\end{equation}
\end{theorem}

\begin{IEEEproof}
The assumed edgewise inequalities imply, by the same shortest-path argument used in Theorem~\ref{thm:empirical-fixed}, that
\[
\kappa_{\min}B_{p,\rho^{\mathcal H}}(\mathcal S)
\leq B_{p,\widehat\rho}(\mathcal S)
\leq\kappa_{\max}B_{p,\rho^{\mathcal H}}(\mathcal S)
\]
for every measurement set $\mathcal S$ intersecting all connected components. Minimizing these inequalities over all such sets of size $m$ yields~\eqref{eq:optimal-bound-comparison}. Furthermore,
\[
 B_{p,\rho^{\mathcal H}}(\widehat{\mathcal S})
 \leq
 \frac{1}{\kappa_{\min}}
 B_{p,\widehat\rho}(\widehat{\mathcal S})
 \leq
 \frac{\kappa_{\max}}{\kappa_{\min}}
 B_{p,\rho^{\mathcal H}}(\mathcal S^{\star}).
\]
The bound in~\eqref{eq:empirical-selection-loss} follows from the optimality of $\mathcal S^{\star}$.
\end{IEEEproof}

Thus, selecting measurement locations using empirical half-widths increases the tight-half-width coverage bound by at most a factor of $\kappa_{\max}/\kappa_{\min}$ relative to the optimal selection based on $\boldsymbol\rho^{\mathcal H}$. Under relative overestimation and underestimation bounded by $\varepsilon$, this factor becomes $1+\varepsilon$ and $(1-\varepsilon)^{-1}$, respectively.

\subsection{Guarantee Correction}
\label{sec:guarantee-correction}
The preceding theorems characterize how half-width estimation errors affect the optimized coverage bounds and measurement-location selection. However, the validity of the resulting reconstruction-error guarantees also depends on the estimated interval midpoints, which influence the baseline construction. In particular, agreement between the optimized coverage bounds does not necessarily imply that the empirical reconstruction-error guarantee is valid. The following corollary establishes a sufficient condition for validity and shows how known estimation-error margins can restore the guarantee.

\begin{corollary}[Validity and correction]
\label{cor:interval-correction}
Let $\mathcal S$ be a fixed measurement set intersecting every connected component of $G$. If every edge satisfies
\begin{equation}
\widehat\rho_{uv}
\geq \rho_{uv}^{\mathcal H}
+|\widehat\mu_{uv}-\mu_{uv}^{\mathcal H}|,
\label{eq:valid-empirical-interval}
\end{equation}
then there exists a reconstruction rule $\A_{\mathcal S}$ such that, for every $1\leq p\leq\infty$,
\begin{equation*}
 \sup_{\boldsymbol h\in\mathcal H}
 E_p(\A_{\mathcal S},\boldsymbol h;\mathcal S)
 \leq B_{p,\widehat\rho}(\mathcal S).
\end{equation*}
More generally, suppose known nonnegative margins $\xi_{uv}$ and $\zeta_{uv}$ satisfy
$\rho^{\mathcal H}_{uv}\leq\widehat\rho_{uv}+\xi_{uv}$
and
$|\mu^{\mathcal H}_{uv}-\widehat\mu_{uv}|\leq\zeta_{uv}$.
Define
\begin{equation}
 \rho_{uv}^{\mathrm{safe}}
 :=\widehat\rho_{uv}+\xi_{uv}+\zeta_{uv}.
 \label{equ:safe}
\end{equation}
Then $B_{p,\rho^{\mathrm{safe}}}(\mathcal S)$ is an achievable worst-case error bound for $\mathcal H$.
\end{corollary}
\begin{IEEEproof}
Condition~\eqref{eq:valid-empirical-interval} is equivalent to containment of the tight reference interval
$[\mu_{uv}^{\mathcal H}-\rho_{uv}^{\mathcal H},
\mu_{uv}^{\mathcal H}+\rho_{uv}^{\mathcal H}]$
within the empirical interval. Hence, the empirical intervals provide valid residual bounds for every $\boldsymbol h\in\mathcal H$. The guarantee follows from~\eqref{eq:physical-guarantee} using the corresponding WNN rule.

For the corrected half-widths, the assumed error margins imply
\begin{equation*}
  \rho_{uv}^{\mathcal H}
+|\widehat\mu_{uv}-\mu_{uv}^{\mathcal H}|
\leq \widehat\rho_{uv}+\xi_{uv}+\zeta_{uv}
=\rho_{uv}^{\mathrm{safe}}.
\end{equation*}
Thus, the intervals centered at $\widehat\mu_{uv}$ with half-widths $\rho_{uv}^{\mathrm{safe}}$ also contain the tight admissible intervals. Applying the same guarantee proves the second claim.
\end{IEEEproof}

\section{Numerical Results}
\label{sec:numerical}
This section evaluates the proposed measurement-location selection scheme for CGM reconstruction through ray-tracing simulations using Sionna~\cite{hoydis2023sionnaRT}. We consider the urban environment shown in Fig.~\ref{fig:simulation-setup}(a) as the ground-truth propagation environment and assume that its geometry can be accurately obtained through 3D reconstruction techniques. Although the known geometry enables ray-tracing-based channel gain predictions, uncertainties in building material properties can still lead to prediction errors. We therefore focus on a practical setting in which the geometry is known but the building material properties remain uncertain.

\subsection{Simulation Setup}
\label{sec:simulation-setup}
\begin{figure}[t]
 \centering
 \subfloat[3D propagation environment.\label{fig:simulation-environment}]{%
  \includegraphics[width=0.48\columnwidth]{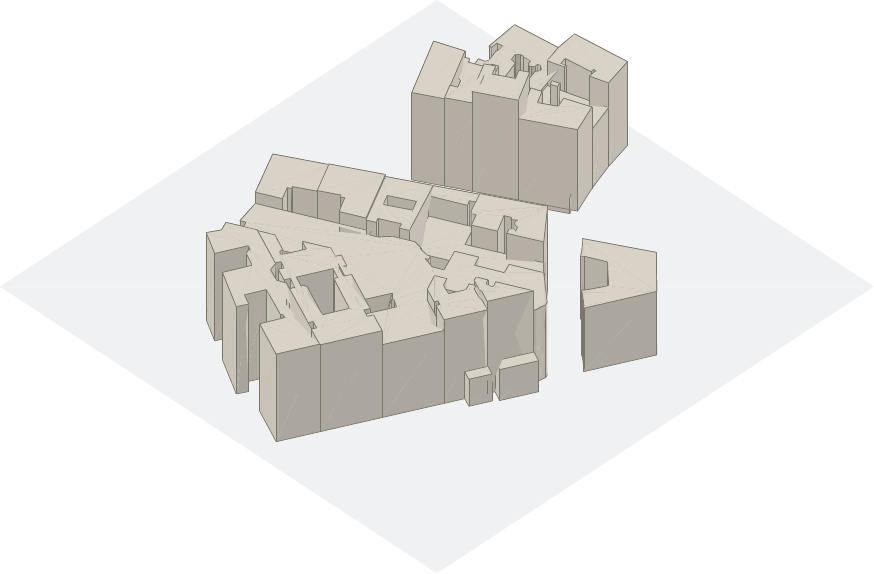}}\hfill
 \subfloat[Ground-truth CGM.\label{fig:ground-truth}]{%
  \includegraphics[width=0.48\columnwidth]{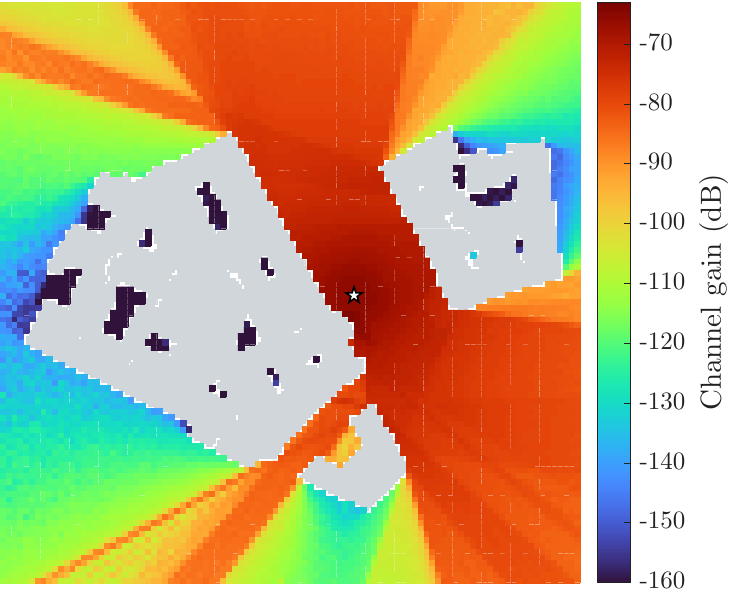}}
 \caption{Ray-tracing environment and ground-truth CGM.}
 \label{fig:simulation-setup}
\end{figure}

The geometry and all simulation parameters other than the building materials are assumed known and fixed. Each building is divided into multiple modules, each of which is randomly assigned one of three materials, namely concrete, marble, or metal. Since the number of possible material configurations grows exponentially with the number of modules, exhaustively generating CGMs for all configurations through ray tracing would be computationally prohibitive. We therefore sample $50$ material configurations and perform ray tracing for each, yielding $50$ CGMs. One CGM is held out as the ground truth, as shown in Fig.~\ref{fig:simulation-setup}(b), while the remaining $49$ CGMs form the prior ensemble used to estimate edge-difference intervals and select measurement locations.


The simulation uses a $200\,\mathrm{m}\times200\,\mathrm{m}$ receiver region and a carrier frequency of $3.5$~GHz. The receiver plane is located at a height of $1.5$~m. We partition the region into $2\,\mathrm{m}\times2\,\mathrm{m}$ square cells, each represented spatially by its geometric center. The representative channel gain of each cell is obtained by averaging the channel gain values in dB within that cell. Connecting cell centers separated by at most $d_{\mathrm{adj}}=2~\mathrm{m}$ yields a spatial graph with $7302$ vertices, $14070$ edges, and $17$ connected components.

\begin{figure}[t]
 \centering
 \includegraphics[width=0.6\columnwidth]{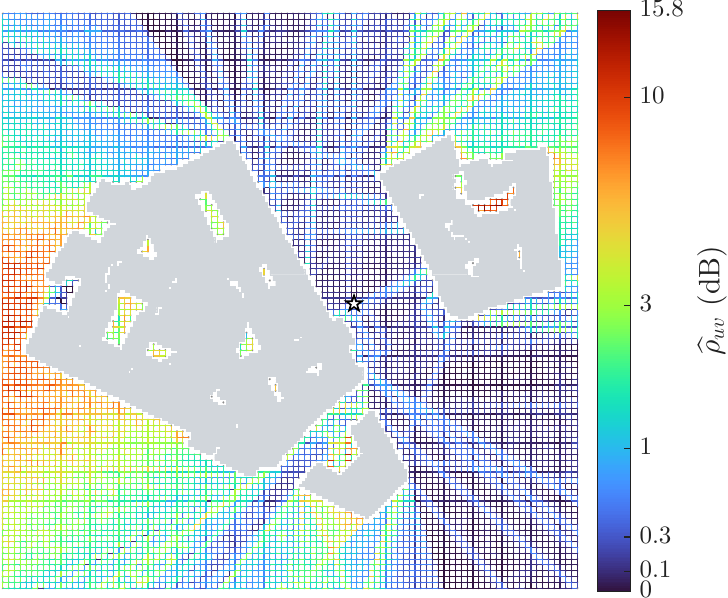}
 \caption{Empirical half-widths $\widehat\rho_{uv}$ on the graph edges connecting adjacent cell centers. Colors are assigned using $\log_{10}(1+\widehat\rho_{uv})$. The colorbar reports the actual half-widths in dB.}
 \label{fig:empirical-weights}
\end{figure}

Using the prior ensemble, we estimate an interval for the gain difference on each oriented edge $(u,v)\in\mathcal E$ from the sample extrema, i.e.,
\begin{equation*}
 a_{uv}=\min_{1\leq j\leq49}
 \left(h_u^{(j)}-h_v^{(j)}\right),~
 b_{uv}=\max_{1\leq j\leq49}
 \left(h_u^{(j)}-h_v^{(j)}\right).
\end{equation*}
The corresponding empirical midpoint $\widehat\mu_{uv}$ and half-width $\widehat\rho_{uv}$ are obtained by applying~\eqref{eq:interval-midpoint-radius} to these empirical endpoints. The held-out ground-truth CGM is excluded from this estimation. Fig.~\ref{fig:empirical-weights} illustrates the resulting empirical edge half-widths, which quantify the observed variation in local gain differences across the sampled material configurations. These half-widths reveal spatially heterogeneous uncertainty in local gain differences even though the geometry is fixed.

\subsection{WNN Reconstruction and Empirical Bounds}
\label{sec:wnn-results}
We consider measurement budgets $m\in\{200,400,\ldots,1600\}$ and error-norm orders $p\in\{1,2,\infty\}$. For each $(m,p)$, measurement locations are selected using Algorithm~\ref{alg:selection} with the empirical half-widths $\widehat{\boldsymbol\rho}$, allowing at most $T=20$ swap-refinement passes with an improvement tolerance of $\epsilon=10^{-8}$. We then construct a $\widehat{\boldsymbol\rho}$-weighted shortest-path forest rooted at the selected locations and obtain the corresponding baseline from the empirical interval midpoints using~\eqref{eq:forest-root-values} and~\eqref{eq:forest-baseline}. The resulting baseline-corrected WNN rule reconstructs the CGM from the selected measurements, with reconstruction errors evaluated over the unmeasured cells $\mathcal U$ according to~\eqref{eq:map-error}.

\begin{figure}[t]
 \centering
 \includegraphics[width=0.6\columnwidth]{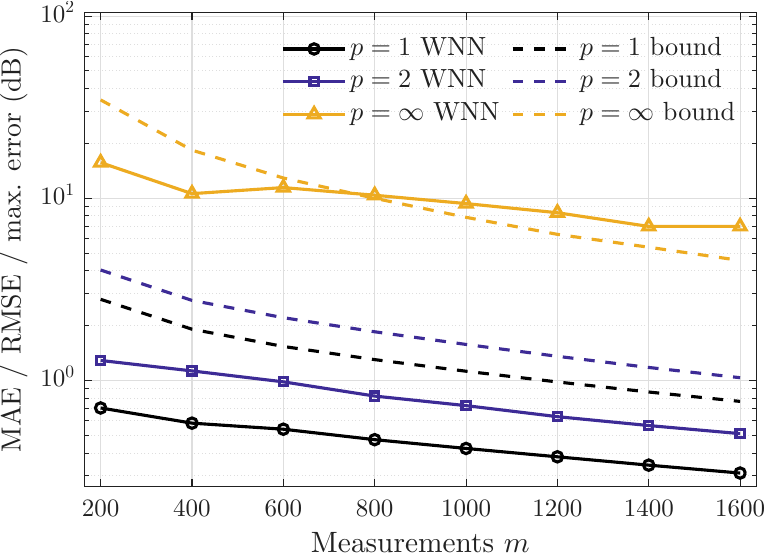}
 \caption{WNN reconstruction errors and empirical bounds for measurement sets separately optimized for $p=1,2,\infty$, with a logarithmic vertical axis.}
 \label{fig:wnn-bound-comparison}
 \label{fig:wnn-results}
\end{figure}

\begin{figure}[t]
 \centering
 \includegraphics[width=0.6\columnwidth]{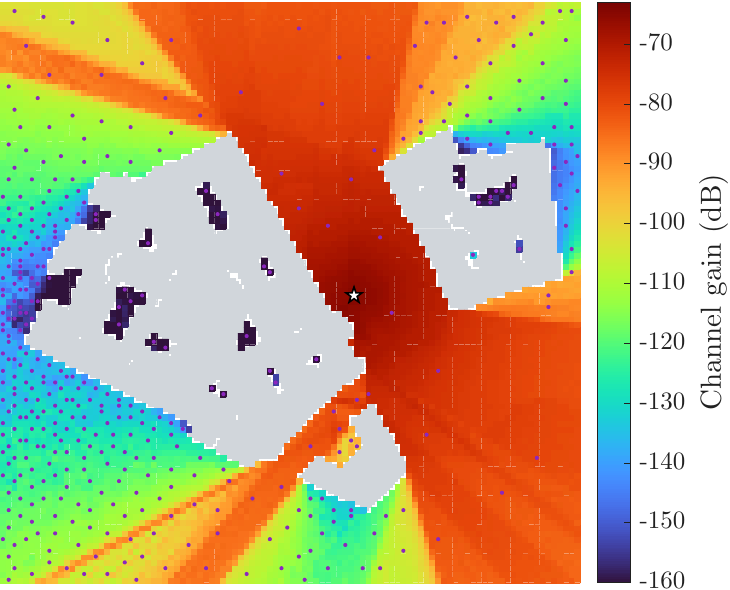}
 \caption{CGM reconstructed using the WNN rule for $p=2$ and $m=400$. Purple points mark the measurement locations.}
 \label{fig:estimated-cgm}
\end{figure}

Fig.~\ref{fig:wnn-bound-comparison} compares the WNN reconstruction errors on the held-out ground-truth CGM with the corresponding empirical bounds for $p=1,2,\infty$, representing MAE, RMSE, and maximum absolute error, respectively. These bounds can be computed before measurement collection and serve as criteria for evaluating measurement-location designs. When the estimated edge-difference intervals are valid for $\mathcal H$, they also provide achievable worst-case reconstruction-error guarantees and can be used to determine sufficient measurement budgets under prescribed error tolerances. For example, at $m=1000$, the empirical bounds are approximately $1.13$~dB for MAE, $1.58$~dB for RMSE, and $7.86$~dB for maximum absolute error, each corresponding to a separately selected measurement set $\widehat{\mathcal S}_{1000,p}$. Under the interval-validity condition, these values provide guaranteed error tolerances achievable with $1000$ measurements.


Fig.~\ref{fig:estimated-cgm} illustrates the reconstructed CGM and selected measurement locations for $p=2$ and $m=400$. Comparing the selected locations with the empirical edge half-width distribution in Fig.~\ref{fig:empirical-weights} suggests that the proposed algorithm tends to allocate more measurements to regions with greater uncertainty in local gain differences.

\subsection{Valid Bounds}
\label{sec:valid-bounds}

\begin{figure}[t]
 \centering
 \includegraphics[width=0.6\columnwidth]{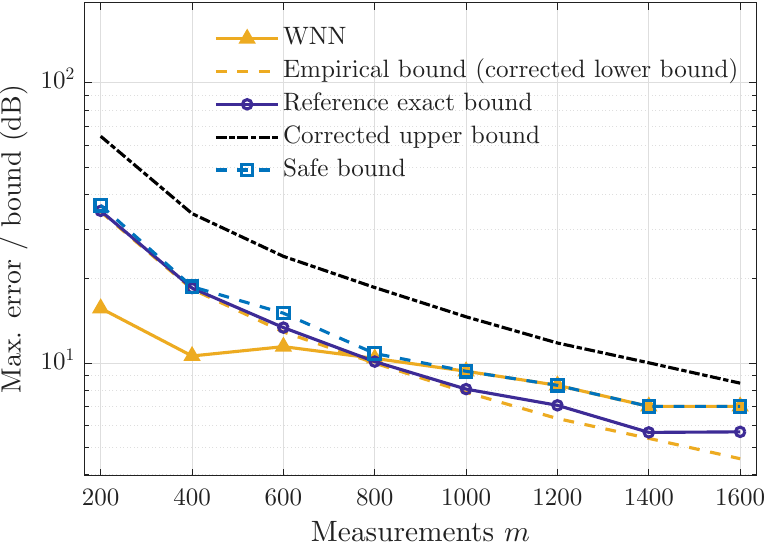}
 \caption{WNN reconstruction error and bounds for $p=\infty$.}
 \label{fig:valid-bounds}
\end{figure}

For $p=\infty$, Fig.~\ref{fig:wnn-bound-comparison} shows that the empirical bound is violated by the WNN reconstruction error when $m\geq800$. This occurs since the empirical edge-difference intervals estimated from the $49$ prior CGMs fail to contain all edgewise gain differences of the held-out ground-truth CGM.

To examine this discrepancy, Fig.~\ref{fig:valid-bounds} presents a reference coverage bound obtained by constructing edge-difference intervals from all $50$ CGMs, including the held-out ground truth. The measurement locations remain those selected using the original $49$ prior CGMs. Comparing the empirical and reference half-widths reveals a maximum relative underestimation of approximately $\varepsilon=0.46$. Applying~\eqref{equ:bounds} gives lower and upper bounds on the reference coverage bound, with the lower bound equal to the empirical coverage bound. The reference bound lies between these two limits across all tested measurement budgets.

The WNN reconstruction in Fig.~\ref{fig:valid-bounds} uses the empirical midpoints and shortest-path forest constructed from the original $49$ prior maps. In contrast, the reference bound corresponds to a baseline optimized for the reference intervals and therefore does not necessarily provide an upper bound on the error of the original WNN rule. To account for both half-width underestimation and midpoint mismatch, we apply~\eqref{equ:safe} with the edgewise margins $\xi_{uv}=\max\{0,\rho_{uv}^{(50)}-\widehat\rho_{uv}\}$ and $\zeta_{uv}=|\mu_{uv}^{(50)}-\widehat\mu_{uv}|$. As shown in Fig.~\ref{fig:valid-bounds}, the resulting safe bound exceeds the observed WNN reconstruction errors for every tested measurement budget.

\begin{remark}
The values of $\varepsilon$, $\xi_{uv}$, and $\zeta_{uv}$ used in Fig.~\ref{fig:valid-bounds} are obtained retrospectively by comparing the empirical intervals with reference intervals that include the held-out ground-truth CGM. These margins are therefore not available before measurement acquisition in practice. The corrected bounds illustrate how known interval-estimation errors can be accounted for, while obtaining reliable and sufficiently tight error margins without access to the ground truth remains an important direction for future research.
\end{remark}

\begin{figure*}[t]
 \centering
 \subfloat[WNN.\label{fig:sampling-wnn}]{%
  \includegraphics[width=0.32\textwidth]{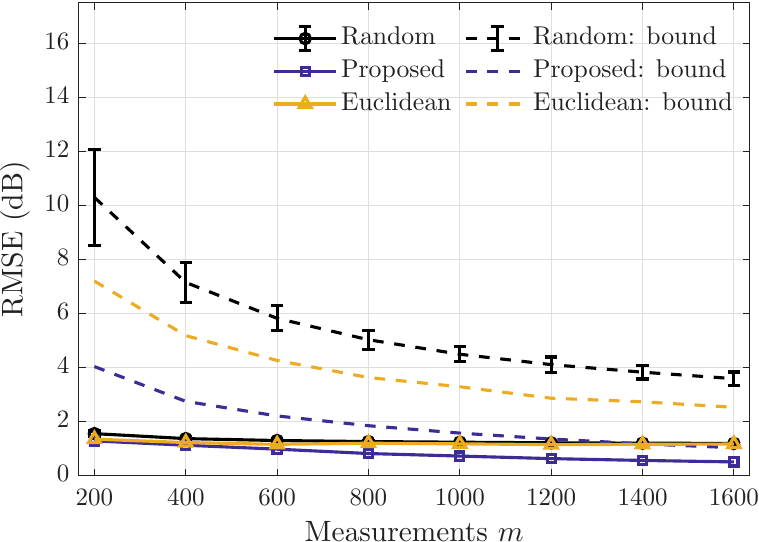}}\hfill
 \subfloat[NN.\label{fig:sampling-nn}]{%
  \includegraphics[width=0.32\textwidth]{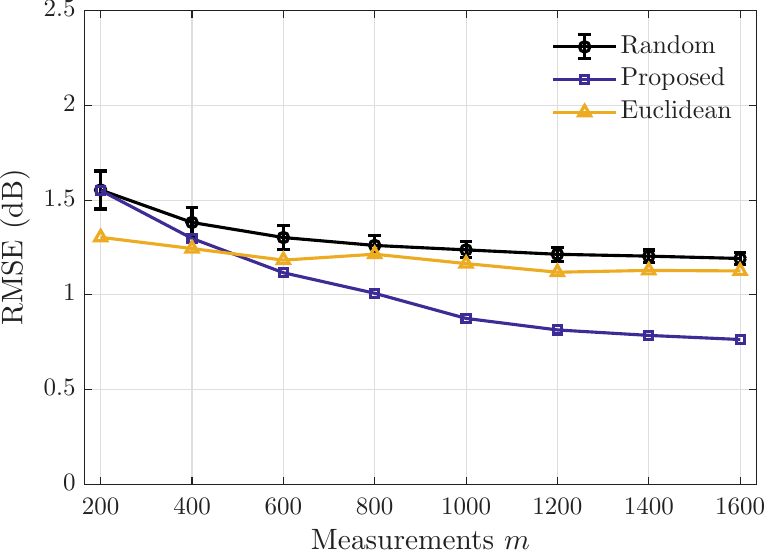}}\hfill
 \subfloat[Ordinary Kriging.\label{fig:sampling-kriging}]{%
  \includegraphics[width=0.32\textwidth]{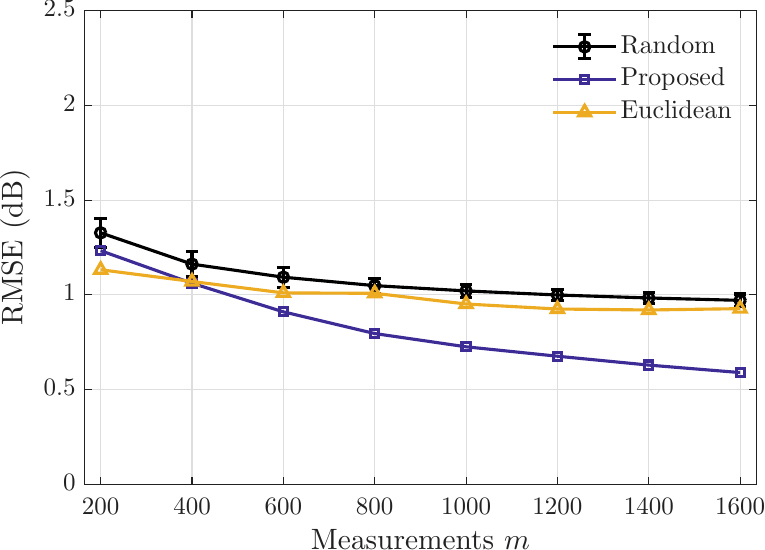}}
 \caption{RMSE versus measurement budget for different measurement-location selection strategies with $p=2$.  Note that ``Random'' denotes component-aware random sampling.}
 \label{fig:sampling-comparison}
\end{figure*}

\subsection{Comparison of Measurement-Location Selection Strategies}
\label{sec:selection-results}

Fig.~\ref{fig:sampling-comparison} compares three reconstruction rules, namely weighted nearest-neighbor (WNN), nearest-neighbor (NN), and ordinary Kriging~\cite{vanbeers2004kriging}, under different measurement-location selection strategies. For NN and ordinary Kriging, we use the mean of the $49$ prior CGMs as a baseline map $\boldsymbol g_0$ and compute the measured residuals $z_s=h_s-g_{0,s}$ for $s\in\mathcal S$. NN estimates each unmeasured residual using that of the nearest measured cell in Euclidean distance. Ordinary Kriging instead predicts the residuals using an exponential covariance model fitted from the prior-ensemble residuals, while estimating an unknown constant residual mean from the measurements. In both methods, the predicted residuals are added back to $\boldsymbol g_0$ to reconstruct the CGM. The fitted covariance model remains fixed across all measurement-selection strategies and budgets.

We fix $p=2$ and compare three measurement-location selection strategies: component-aware random sampling, Euclidean-distance-based selection, and the proposed uncertainty-aware selection method. Component-aware random sampling ensures at least one measurement in each connected component and selects the remaining locations uniformly at random. The Euclidean-distance-based method applies Algorithm~\ref{alg:selection} using Euclidean distances between cell centers, whereas the proposed method uses empirical uncertainty-weighted graph distances. For each strategy and measurement budget, all three reconstruction rules use the same measurement set. For random sampling, we generate 30 independent measurement sets. The corresponding curves show the mean RMSE, with error bars indicating one standard deviation. Since the theoretical error guarantee applies to WNN under valid edge-difference intervals, empirical coverage bounds are shown only in Fig.~\ref{fig:sampling-comparison}(a).

Fig.~\ref{fig:sampling-comparison} compares the reconstruction performance under the three measurement-location selection strategies. As shown in Fig.~\ref{fig:sampling-comparison}(a), the proposed algorithm consistently achieves smaller empirical coverage bounds than the alternative strategies across the tested measurement budgets. This indicates that accounting for spatially varying uncertainty can improve the effectiveness of measurement locations in controlling reconstruction errors. Figs.~\ref{fig:sampling-comparison}(b) and (c) further show that the proposed selection method also performs favorably with NN and ordinary Kriging, particularly at larger measurement budgets. Although the theoretical guarantees are established for the corresponding WNN reconstruction rule under valid prior constraints, these results suggest that the selected measurement locations can also benefit other reconstruction methods.

\subsection{Distribution of Reconstruction-Error Bounds}

\begin{figure}[t]
 \centering
 \includegraphics[width=0.7\columnwidth]{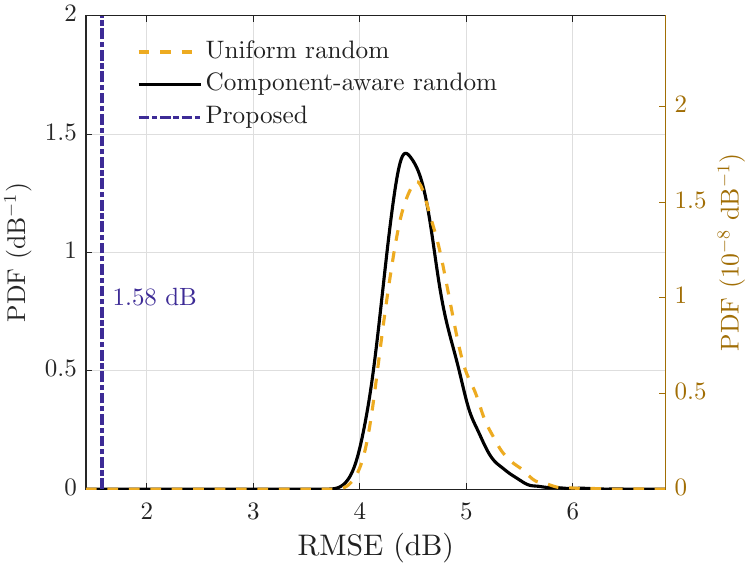}
\caption{Estimated PDF of RMSE bounds under component-aware and uniform random sampling for $m=1000$ and $p=2$.}
 \label{fig:sampling-bound-density}
\end{figure}

To investigate how the RMSE bound varies with randomly selected measurement locations, Fig.~\ref{fig:sampling-bound-density} presents the estimated distributions under component-aware and uniform random sampling for $m=1000$ and $p=2$. The bound achieved by Algorithm~\ref{alg:selection} is included for comparison. Component-aware random sampling ensures at least one measurement in each connected component, thereby yielding a finite bound. In contrast, uniform random sampling selects measurement locations without this restriction. Let $p_{\mathrm{cov}}$ denote the probability that a uniformly selected measurement set covers all connected components. This probability can be readily calculated from the sizes of the connected components and is approximately $1.24\times10^{-8}$ in the considered setting.

For uniform random sampling, we estimate the probability density function (PDF) of the finite RMSE bounds using measurement sets drawn uniformly from those satisfying the coverage condition. Multiplying this conditional PDF by $p_{\mathrm{cov}}$ gives the density of the finite part of the unconditional distribution, shown on the right vertical axis. The remaining probability mass, $1-p_{\mathrm{cov}}$, is concentrated at $+\infty$. As shown in Fig.~\ref{fig:sampling-bound-density}, the finite bounds under component-aware random sampling and uniform random sampling conditioned on component coverage are both concentrated around $4$--$5$~dB. In contrast, the proposed method achieves a bound of $1.58$~dB, well below the range where the random sampling bounds are concentrated. These results demonstrate that component coverage is necessary for obtaining a finite bound, while accounting for spatially varying uncertainty is important for further reducing it.

\section{Conclusion}
\label{sec:conclusion}

This paper studied worst-case reconstruction-error guarantees for CGMs under incomplete prior knowledge and limited measurements within a mini-minimax framework. We developed a graph-based outer relaxation of the admissible CGM class using a baseline map and edgewise bounds on residual variation. For a fixed measurement set and baseline, we derived the exact minimax risk of the relaxed class and constructed a baseline-corrected WNN rule that attains it. By further optimizing the baseline, we obtained a computable coverage bound that serves as a criterion for measurement-location selection and provides an achievable worst-case reconstruction-error guarantee for every admissible CGM when the prior constraints are valid. Based on this bound, we developed a practical measurement-location selection algorithm. We further analyzed how inaccuracies in prior estimates of local channel-gain variation affect the reconstruction-error bounds and measurement-selection performance. We also established conditions under which valid worst-case reconstruction-error guarantees can be obtained. Ray-tracing simulations illustrated the usefulness of the proposed bound for measurement placement and budget determination, while highlighting the importance of valid prior uncertainty estimates for reliable worst-case guarantees.

%
%

\appendices
\section{Proof of Theorem~\ref{thm:fixed-set}}
\label{app:fixed-set}
\begin{IEEEproof}
Suppose first that $\mathcal S$ intersects every connected component of $G$. For any $\boldsymbol h=\boldsymbol g+\boldsymbol r$ in the relaxed class, the WNN rule in~\eqref{eq:wnn} satisfies $\widehat h_k-h_k=r_{s(k)}-r_k$.
By~\eqref{eq:path-residual-bound} and the definition of $s(k)$,
$|\widehat h_k-h_k|\leq D_W(k,s(k))=d_W(k,\mathcal S)$.
Aggregating these pointwise bounds over $\mathcal U$ according to~\eqref{eq:map-error} yields
$E_p
\bigl(\A_{\mathcal S}^{\mathrm{WNN},\boldsymbol g},
\boldsymbol h;\mathcal S\bigr)
\leq B_{p,W}(\mathcal S)$
for every $1\leq p\leq\infty$. Hence, the minimax risk is at most $B_{p,W}(\mathcal S)$.

To establish the matching lower bound, let
$d_k=d_W(k,\mathcal S)$ and
$\boldsymbol d=(d_1,\ldots,d_K)^{\mathsf T}$.
For every edge $(u,v)\in\mathcal E$, the shortest-path distances satisfy
$d_u\leq W_{uv}+d_v$ and $d_v\leq W_{uv}+d_u$.
It follows that $|d_u-d_v|\leq W_{uv}$.
Moreover, $d_s=0$ for every $s\in\mathcal S$. It follows that both $\boldsymbol h^+=\boldsymbol g+\boldsymbol d$ and $\boldsymbol h^-=\boldsymbol g-\boldsymbol d$ belong to $\boldsymbol g+\F_G(\boldsymbol W)$ and produce the same measurements, i.e.,
$M_{\mathcal S}\boldsymbol h^+
=M_{\mathcal S}\boldsymbol h^-
=M_{\mathcal S}\boldsymbol g$.

Any deterministic reconstruction rule therefore produces the same estimate for $\boldsymbol h^+$ and $\boldsymbol h^-$. Their normalized $\ell_p$ distance over $\mathcal U$ equals $2B_{p,W}(\mathcal S)$. By the triangle inequality,
\begin{equation*}
 2B_{p,W}(\mathcal S)
 \leq
  E_p(\A_{\mathcal S},\boldsymbol h^+;\mathcal S)
 +
  E_p(\A_{\mathcal S},\boldsymbol h^-;\mathcal S).
\end{equation*}
Thus, at least one of the two reconstruction errors is no smaller than $B_{p,W}(\mathcal S)$. Since this holds for any deterministic reconstruction rule, the minimax risk is at least $B_{p,W}(\mathcal S)$. Together with the upper bound, this proves~\eqref{eq:exact-risk}.

Finally, suppose that some connected component contains no measured cell. Adding an arbitrary constant to all residuals within that component preserves both the edge constraints and the observed measurements. Two such residual maps can therefore be chosen with arbitrarily large separation on the unmeasured cells while remaining indistinguishable from the measurements. The same triangle-inequality argument then implies an arbitrarily large worst-case reconstruction error. Hence, the minimax risk is infinite.
\end{IEEEproof}

\section{Proof of Theorem~\ref{thm:baseline}}
\label{app:baseline}
\begin{IEEEproof}
Assume first that $\mathcal S$ intersects every connected component of $G$. For any baseline $\boldsymbol g$,~\eqref{eq:interval-residual-envelope} gives
$W_{uv}(\boldsymbol g)\geq\rho_{uv}$
for every $(u,v)\in\mathcal E$. Hence, every path has $\boldsymbol W(\boldsymbol g)$-weighted length no smaller than its $\boldsymbol\rho$-weighted length, implying
$d_{W(\boldsymbol g)}(k,\mathcal S)\geq d_{\rho}(k,\mathcal S)$
for every $k\in\mathcal K$. Aggregating over $\mathcal U$ according to~\eqref{eq:coverage} yields
\begin{equation}
 B_{p,W(\boldsymbol g)}(\mathcal S)
 \geq B_{p,\rho}(\mathcal S).
 \label{eq:baseline-lower-bound}
\end{equation}

To attain this lower bound, let
$d_k=d_{\rho}(k,\mathcal S)$
and let $q_k$ be the minimum number of edges among all paths from $k$ to $\mathcal S$ having $\boldsymbol\rho$-weighted length $d_k$. For every measured cell $s\in\mathcal S$, we have $d_s=q_s=0$. For each $v\in\mathcal U$, choose a neighboring parent $u$ satisfying
\begin{equation}
 d_v=\rho_{uv}+d_u,
 \label{eq:forest-parent}
\end{equation}
together with $q_v=1+q_u$. Such a parent exists along a shortest path with the minimum number of edges. Since $q$ strictly decreases from each child to its parent, the selected edges form an acyclic forest rooted at $\mathcal S$, even when some edge weights are zero. Moreover,~\eqref{eq:forest-parent} ensures that the forest path from each cell $k$ to its measured root has total $\boldsymbol\rho$-weight $d_k$.

Set $g_s=0$ for every root $s\in\mathcal S$ and recursively assign
$g_v=g_u-\mu_{uv}$
to each child $v$ of parent $u$, using the signed midpoint corresponding to the orientation from $u$ to $v$. Since the forest is acyclic, this assignment is well defined. On every forest edge,
$g_u-g_v=\mu_{uv}$
and hence~\eqref{eq:interval-residual-envelope} gives
$W_{uv}(\boldsymbol g)=\rho_{uv}$.
Therefore, the same forest path has $\boldsymbol W(\boldsymbol g)$-weighted length $d_k$, which implies
$d_{W(\boldsymbol g)}(k,\mathcal S)\leq d_k$.
Combining this with the lower bound above yields
\begin{equation*}
 d_{W(\boldsymbol g)}(k,\mathcal S)
 =
 d_{\rho}(k,\mathcal S),
 \qquad k\in\mathcal K.
\end{equation*}
Consequently,
$B_{p,W(\boldsymbol g)}(\mathcal S)
=B_{p,\rho}(\mathcal S)$
for every $1\leq p\leq\infty$, attaining~\eqref{eq:baseline-lower-bound} and proving~\eqref{eq:optimal-baseline}. The same baseline is optimal for all $p$ since it reproduces the entire distance-to-measurement vector induced by $\boldsymbol\rho$. Since the midpoint conditions are imposed only on the forest edges, no consistency around graph cycles is required.

Finally, if a connected component contains no measured cell, its distance to $\mathcal S$ is infinite for every baseline. Equivalently, Theorem~\ref{thm:fixed-set} implies that the corresponding minimax risk is infinite.
\end{IEEEproof}

\bibliographystyle{IEEEtran}
\bibliography{references}

\end{document}